\documentclass[12pt]{article}
\usepackage{latexsym}
\usepackage{amsmath}
\usepackage{amsfonts}
\usepackage{amssymb}
\usepackage{amsthm}
\usepackage{booktabs}
\usepackage{fullpage} 
\usepackage{setspace}
\usepackage{graphicx}
\usepackage{tikz}
\usetikzlibrary{arrows}
\usetikzlibrary{arrows.meta}
\usepackage{hyperref}
 \hypersetup{
    colorlinks   = true,
     citecolor    = blue,
     linkcolor=blue,
     urlcolor=blue
}
\usepackage{natbib}
\usepackage{bm}
\usepackage{algorithm}
\usepackage{algpseudocode}

\newcommand\beq{\begin{equation}}
\newcommand\eeq{\end{equation}}
\newcommand\bit{\begin{itemize}}
\newcommand\eit{\end{itemize}}
\newcommand\bea{\begin{eqnarray}}
\newcommand\eea{\end{eqnarray}}
\newcommand\beas{\begin{eqnarray*}}
\newcommand\eeas{\end{eqnarray*}}
\newcommand\beqa{\begin{eqnarray}}
\newcommand\eeqa{\end{eqnarray}}

\newtheorem{theorem}{Theorem}
\newtheorem{lemma}{Lemma}
\newtheorem{proposition}{Proposition}
\newtheorem{corollary}{Corollary}
\newtheorem{definition}{Definition}
\newtheorem{assumption}{Standing Assumption}
\theoremstyle{remark}

\begin{document}

\title{Congestion Games with Resource-Dependent Weights and Weight-Scaled Payoff Functions}
\author{Grigorii Siialov \quad Alex Suzdaltsev \quad Iakov Zhukov\footnote{Siialov: HSE University, Saint Petersburg (e-mail: 
grisiol294@gmail.com), Suzdaltsev: HSE University, Saint Petersburg (e-mail: asuzdaltsev@gmail.com), Zhukov: HSE University, Saint Petersburg (e-mail: 
iavzhukov@hse.ru).
Support from the Basic Research Program of HSE University is gratefully acknowledged (HSE-BR-2025-077).}}

\maketitle

\begin{abstract}
We consider the question of pure equilibrium existence in a class of weighted congestion games where each player's payoff is scaled by her weight and this weight may be resource-dependent. A prominent example of such a game is the proportional resource allocation game. First, we show that, with two resources and any number of players, a pure-strategy Nash equilibrium (PNE) exists under appropriate monotonicity assumptions despite the possibility of improvement cycles. Second, we provide an example showing that in general a PNE need not exist even in the (singleton) resource allocation game, thus providing a counterexample to a conjecture in \cite{gusev2024existence}. Third, we show that, when the payoffs are sub-exponential, an approximate PNE with vanishing relative error exists for every fixed number of resources when the number of players is large. We discuss some unexpected differences between utility-maximization and cost-minimization games along the way.

\vspace{2em}

\vspace{2em}

\end{abstract}

\newpage

\section{Introduction}\label{sec:intro}

Congestion games, introduced by \citet{rosenthal1973class}, are a canonical
model of strategic interaction in which agents compete for shared resources. Each player chooses a subset of resources, and the payoff she derives from a
resource depends on how heavily that resource is used. 
This structure appears in diverse applications, including traffic and telecommunication networks, and economic competition in segmented markets. A key question is whether such a system has a stable state from which no agent would prefer to deviate, i.e., a pure-strategy Nash equilibrium (PNE). This question has given rise to a rich literature that we review in Section~\ref{sec:literature}, summarizing several of the key results in Table~\ref{tab: summary}.

In this paper, we study a class of congestion games with two distinctive features. First, a player's weight (effect on congestion) may depend on the resource: player $i$ contributes $w_{ir}>0$ to the load $\ell_r$ on resource $r$. Second,
a player's payoff at a resource is scaled by her weight there. In the
utility-maximization version, player $i$ obtains a utility of $w_{ir} f_r(\ell_r)$ from
resource $r$, where $f_r$ is positive and decreasing; in the
cost-minimization version, she incurs a cost of $w_{ir} c_r(\ell_r)$, where $c_r$ is
positive and increasing. A player's total payoff is the sum of her payoffs at
the resources she uses. We refer to these games as RDWS (Resource-Dependent-Weight-Scaled) games. 

In general, a utility-maximization game can be turned 
into an equivalent cost-minimization game by negating the payoffs. Here, since $f_r$ is positive, setting $\tilde{c}_r:=-f_r$ would violate the positivity of cost functions.\footnote{Other simple transformations like $\tilde{c}_r:=a_r-f_r$ may preserve positivity but they break strategic equivalence, see Section~\ref{sec: model} for more detail.} Thus, the cost-minimization games with positive cost are a different class of games than utility-maximization games with positive utilities. As we will see, the two versions indeed behave differently.

RDWS games arise naturally in several contexts. In the cost-minimization case,
they are analogous to \emph{weighted congestion games with facility-dependent demands} in \cite{harks2011characterizing} and \emph{proportional congestion games with
resource-dependent demands} in \citet{harks2016congestion}.
\citet{harks2011characterizing} propose the following interpretation of such
games. The weight $w_{ir}$ is the (fixed) quantity of resource $r$ demanded by player
$i$, and $c_r(\ell_r)$ is the price per unit of $r$, which increases with
aggregate demand. Each player pays for her demand at the prevailing price, so
that congestion affects players through the prices they face.

The second interpretation of RDWS games arises from their intimate connection to proportional resource allocation. Take, for instance, a utility-maximization game with $f_r(x) = \mu_r/x$, so a player's utility at a resource $r$ becomes
\begin{equation}\label{eq:rag}
  u_{ir} = w_{ir}\frac{\mu_r}{\ell_r}=\frac{w_{ir}}{\sum_{j:\, s_j = r} w_{jr}}\mu_r,
\end{equation}
where $s_j$ is the strategy of player $j$.
Thus, in this case we get the (proportional) \emph{resource allocation game}: the players who
choose $r$ split its total manna $\mu_r>0$ in proportion to their weights at $r$. Versions of this game have been studied under different names and
interpretations. In the
\emph{project games} of \citet{BILO202397}, agents such as scientists or investors
choose projects, and a project's reward is shared in proportion to the agents'
capacities to contribute to it. In the \emph{ponds dilemma} of \citet{gusev2024existence}, students
choose among PhD programs, and a student's share of a program's resources
depends on her strength relative to the other admitted students.  In the \emph{PPA game} of \citet{xu2025ppa}, content
creators on platforms choose topics and share the
consumers' attention according to the quality of their content. Another
example, mentioned by \citet{gusev2024existence}, is entrepreneurs choosing
market niches: the manna of a niche is the profit it offers, and an
entrepreneur's weight reflects her ability to succeed in that niche. We return
to this example in Section~\ref{sec: utility asympt}, where we consider an example in which some entrepreneurs can operate in several
niches at once.

However, \emph{every} RDWS game can be regarded as a generalized proportional resource
allocation game. Indeed, we can write
\begin{equation*}
  u_{ir} = w_{ir} f_r(\ell_r) = \frac{w_{ir}}{\ell_r}\ell_r f_r(\ell_r) = \frac{w_{ir}}{\sum_{j:\, r\in s_j} w_{jr}}\, y_r(\ell_r),
  \qquad \text{where } y_r(x) := x f_r(x).
\end{equation*}
The players at resource $r$ thus share an aggregate output $y_r(\ell_r)$, each
receiving a fraction equal to her share of the load, exactly as in
\eqref{eq:rag}. The only difference is that the output now varies with the
load.  
The same reformulation applies to cost-minimization games, with
the cost of player $i$ at resource $r$ written as
$(w_{ir}/\ell_r)\cdot (\ell_r c_r(\ell_r))$ where $\ell_r c_r(\ell_r)$ is the total cost to be shared.
A cost-minimization
RDWS game is therefore a game of proportional cost sharing, which is a well-known fact.\footnote{See, e.g., \cite{KolliasRoughgarden2015}.}

The dependence of weights on resources is essential. Under the generalized resource allocation interpretation, this reflects the natural idea that a player's earning ability is different in different niches. Moreover, if player $i$ had the
same weight $\tilde w_i$ at every resource, this weight would multiply her
payoffs from all strategies by the same factor and would be irrelevant for her
decision. The game would then be strategically equivalent to an unscaled weighted congestion game 
and the existing results for such games would apply.

Theorem 3 in \cite{harks2016congestion} implies that in arbitrary cost-minimization RDWS games, a PNE is guaranteed to exist for all strategy sets and weights if and only if the functions $c_r$ are affine. One may show that this extends to utility-maximization games. However, this leaves open the questions of what happens in special cases of a small number of resources and/or singleton games.\footnote{Indeed, the disequilibrium constructions in \cite{harks2016congestion} and in \cite{harks2012existence} (the earlier 2012 result is used in proving the 2016 result) involve non-singleton games with a potentially large number of resources.} This also leaves open the question of whether an approximate PNE with a good degree of approximation exists. These are the questions we tackle in this paper. 

\subsection{Our results}
We show that: (i) a PNE always exists in RDWS games with two resources (even though these games may have improvement cycles) under appropriate monotonicity assumptions; (ii) a PNE need not exist even in singleton RDWS games; (iii) RDWS games perform surprisingly well when it comes to approximate equilibria; namely, we show that a large nonparametric set of RDWS games admits an approximate PNE with arbitrarily small error when the number of players is sufficiently large; (iv) the utility-maximization and cost-minimization games behave differently, which is also somewhat surprising.  

\paragraph{Two resources.} We first show that with two resources, every
cost-minimization RDWS game has a PNE, for arbitrary positive, continuous, and
increasing cost functions. In the
utility-maximization case, we obtain the same conclusion under an additional
assumption, which we call own-weight monotonicity: a player's payoff at a
resource does not decrease when her own weight at that resource increases. This assumption holds whenever $f_r$ does not decrease too fast, and in
particular it holds in the resource allocation game. We show by example that
it cannot be dropped: without it, a game with two resources and five players
may have no PNE.

Our existence proofs for two resources do not rely on a potential function. In fact, we show
that two-resource RDWS games, both with costs and with own-weight monotone
utilities, may fail to have the finite improvement property (FIP) as sequences of best responses may cycle. We
instead analyze an algorithm that alternates between the two resources. At
each step, the players located at the current resource are offered the
opportunity to switch to the other one, in an order determined by the ratios
of their weights at the two resources. The algorithm modifies the procedure
that \citet{gusev2024existence} used for the two-resource resource allocation
game, the modification being that it starts from the profile in which all
players use the same resource. With this initial profile, the set of players
who switch at a given step is smaller than the set who switched at the
preceding step, in a partial order that compares total weights at both
resources. Since the set of players is finite, such a decreasing sequence
cannot continue indefinitely, so the algorithm terminates, and it can only
terminate at a PNE. This monotonicity argument appears to be more direct than the acyclicity argument of \cite{gusev2024existence}; ultimately, it enables us to generalize the existence proof from the resource allocation game to the whole class of RDWS games (under own-weight monotonicity in the utility case). 
We also discuss why the classical argument of
\citet{milchtaich1996congestion} for two resources does not extend to our
setting and show that the number of players' switches in the course of our algorithm is no more than $n^2$ where $n$ is the total number of players.

\paragraph{Singleton games with more than two resources.} We next show that with more than two
resources, a PNE need not exist even in singleton RDWS games in which every
resource is available to every player. Our example is a resource allocation
game with six players and four resources. Since payoffs of the form
\eqref{eq:rag} satisfy own-weight monotonicity, the example shows that the
assumption sufficient for two resources is not sufficient in general. This example also serves as a counterexample to the conjecture of \citet{gusev2024existence} that the resource
allocation game always has a PNE. A second example, with four players and four
resources, shows that a PNE need not exist under cost minimization. 
These examples complement the no-PNE example of \citet{xu2025ppa}, who study a version of the resource allocation game in which zero weights are allowed, so that some resources are effectively unavailable to some players.

\paragraph{Many players.} Finally, we show that, despite the negative results discussed above, approximate equilibria with arbitrarily small relative error exist when the number of players $n$ is sufficiently large. 
More precisely, we show that, given a sequence of games $(\Gamma_n)_{n=1}^{\infty}$ indexed by the number of players, having the same set of resources $R$ and satisfying the assumptions that we will discuss momentarily, and any $\varepsilon > 0$, there exists $n_0$ such that for every $n>n_0$, the game $\Gamma_n$ has a $(1+\varepsilon)$-approximate PNE, i.e., a profile at which no player can
increase her utility (respectively, decrease her cost) by more than a factor of $1+\varepsilon$ through a unilateral deviation.  In asymptotic notation, we establish the existence of $(1+o(1))$-approximate PNE as $n\to\infty$. This implies that despite the well-known fact that the proportional sharing rule does not always yield a PNE in weighted congestion games \citep{fotakis2005selfish}, under certain assumptions it nevertheless yields an approximate PNE with arbitrarily small error, and this holds even in games with resource-dependent weights.

Our proofs use an
approximate potential that is an integral analog of Rosenthal's
potential; e.g., in the costs case,
\begin{equation*}
  \Phi_c(\bm s) = \sum_{r \in R} \int_{A}^{\ell_r(\bm s)} c_r(x)\, dx,
\end{equation*}
where $A>0$ is the lower bound on the weights. 
Although $n$-independent approximation guarantees in the literature are
often obtained by adding a further term to such an integral
(\citealp{giannakopoulos2023unifying}; for polynomial costs, also
\citealp{christodoulou2019price,caragiannis2021approximate}), the integral
alone suffices for our purposes: we show that a minimizer of $\Phi_c(\bm s)$ is the desired $(1+o(1))$-PNE. One should note that at the same time, the games we consider need not have $(1+o(1))$-FIP: the $(1+o(1))$-PNE may coexist with improvement cycles with relatively large gains, and $\Phi_c$ is an $\alpha$-approximate potential only for larger values of $\alpha$. 

For the asymptotic results, we assume that all weights lie in a fixed interval bounded away from zero, and the functions $f_r$ converge to zero (respectively, the functions
$c_r$ diverge to infinity) \emph{sub-exponentially}, i.e., more slowly than any exponential function. This covers polynomial cost functions widely studied in the literature \citep{hansknecht2014approximate,christodoulou2019price,caragiannis2021approximate}.
Our result holds for
arbitrary strategy sets, not only for singleton ones. 
Interestingly, the utility and cost versions of this result rely on different assumptions
about how the population grows. We classify players into \emph{opportunity types} according to their
strategy sets. In the utility case, it is enough that \emph{every resource} be
available to some opportunity type whose number of players tends to infinity, while other
types may remain bounded in number. We show by example that this condition is
not sufficient in the costs case. There, we require instead that the number of
players of \emph{every opportunity type} that remains present tends to infinity.

\paragraph{Utility maximization versus cost minimization.} The comparison
between the two cases is a recurring theme of the paper. Without restrictions
on the sign of payoffs, the two cases would be equivalent; 
however, as we discussed above, under the maintained positivity of both utility and costs this is no longer true.
The two cases indeed lead to different
conclusions: with two resources, the cost case requires fewer assumptions than the utility case, whereas with a large number of players, the opposite is true, as we described in the previous paragraph.

\subsection{Further related literature}\label{sec:literature}

\paragraph{Exact equilibria.} A large body of research has shown that PNE existence in congestion games depends crucially on the degree of player heterogeneity and the richness of players' strategy spaces. In Table~\ref{tab: summary}, we organize the classic results around three conditions: (i) all players have the same weight (i.e., effect on congestion); (ii) the cost function at every resource is player-independent, and (iii) each player is allowed to choose only singleton subsets of resources (i.e., only one resource at a time). We note that any two of these three conditions imply the existence of a PNE while no single one does. 

\begin{table}[h!]
\centering
\begin{tabular}{cccccl}
\toprule
& \begin{tabular}[b]{@{}c@{}}Player-\\independent\\ weights\end{tabular} &
\begin{tabular}[b]{@{}c@{}}Player-\\independent\\ cost functions\end{tabular} &
\begin{tabular}[b]{@{}c@{}}Singleton\\ strategies\end{tabular} &
\begin{tabular}[b]{@{}c@{}}PNE always\\ exists\end{tabular} &
References\\
\midrule
1 & yes & yes & no  & yes & \cite{rosenthal1973class}\\
2 & yes & no  & yes & yes & \cite{milchtaich1996congestion}\\
3 & no  & yes & yes & yes & \begin{tabular}[t]{@{}l@{}}\cite{fotakis2002structure};\\
\cite{even2003convergence}\end{tabular}\\
4 & yes & no  & no  & no  & 
\begin{tabular}[t]{@{}l@{}}\cite{konishi2004uniqueness};\\
\cite{milchtaich2006equilibrium}\end{tabular}\\
5 & no  & yes & no  & no  & \begin{tabular}[t]{@{}l@{}}\cite{libman2001atomic};\\
\cite{fotakis2005selfish}\end{tabular}\\
6 & no  & no  & yes & no  & \cite{milchtaich1996congestion}\\
\bottomrule
\end{tabular}
\caption{PNE existence in congestion games: any two of the three conditions
guarantee a PNE, while no single one does. Cost functions are
nondecreasing; in games with weights, the weight of a player is the same at
every resource.}
\label{tab: summary}
\end{table}

Some of the positive results in Table~\ref{tab: summary} have been considerably generalized. Thus, \cite{ackermann2009pure} showed that rows 2 and 3 of the table are still valid if one replaces ``singleton strategies" with ``strategies that are bases of a matroid on the set of resources". \cite{even2003convergence} showed that the lexicographic argument used to establish existence in row 3 can be applied (with unscaled costs) when players' weights are resource-dependent,\footnote{In \cite{even2003convergence}, who consider load balancing games, this corresponds to the case of \emph{unrelated machines}. Load balancing games are similar to singleton weighted congestion games, see \cite{vocking2007selfish} for a survey.} and \cite{harks2013strong} pushed this argument even further. Likewise, the negative results in Table~\ref{tab: summary} have been qualified. Thus, \cite{harks2012existence} showed that the nonexistence in row 5 of the table is always possible for some weights and strategy sets unless the cost functions are affine or exponential (with a common rate parameter). In these special cases, a PNE exists despite its nonexistence in general.\footnote{The families of cost functions for which a PNE is guaranteed to exist are called \emph{consistent}, see also Section~\ref{sec: disc 4}.}

Similarly, PNE existence may be rescued under player-specific cost functions if these functions have a special structure. \cite{mavronicolas2007congestion} show that a PNE always exists in weighted congestion games when a player's cost at a resource is equal to $c_{ir}(x)=a_r x+b_{ir}$ where $b_{ir}$ may be player-specific. \cite{milchtaich2009weighted} and \cite{gairing2013congestion} show that a PNE need not exist even in singleton games if $a_rx$ is replaced with an arbitrary nondecreasing function $\tilde{c}_r(x)$. In the present paper, the (multiplicative) player-specific coefficient is not free---it is equal to the player's weight, so the no-PNE examples in  \cite{milchtaich2009weighted} and \cite{gairing2013congestion} do not apply.
\cite{gairing2013congestion} characterize all sets of player-specific cost functions for which a PNE is guaranteed to exist in unweighted and weighted congestion games. For the weighted games, these are only affine or exponential functions such that for any two players they are affine transformations of each other.

\paragraph{Approximate equilibria.}
When exact equilibria may fail to exist,
it is natural to ask how close to equilibrium players can be.
\citet{chen2006network} obtain approximate equilibria in weighted network
design games by potential-function arguments, and
\citet{christodoulou2011performance} study the efficiency of approximate
equilibria in linear congestion games. For polynomial cost functions, the
approximation factors established by \citet{hansknecht2014approximate},
\citet{christodoulou2019price}, and \citet{caragiannis2021approximate} depend
on the degree of the polynomials (and, in the case of
\citet{christodoulou2019price}, on the range of player weights) but not on the
number of players, so the relative error does not vanish as games grow. For
general nondecreasing cost functions, \citet{christodoulou2023existence} show
that an $n$-approximate equilibrium always exists and that some games have no
$\Theta(n/\ln n)$-approximate equilibrium, so that the guarantee deteriorates
as $n$ increases. Our large-$n$ results point in the opposite direction (we establish the existence of a $(1+o(1))$-approximate PNE), but there is
no contradiction: the lower bound in \cite{christodoulou2023existence} relies on a number of resources that grows
with $n$,  whereas we fix the set of resources. See Section~\ref{sec: disc 5} for more detail.

\subsection{Organization of the paper}
The rest of the paper is organized as follows. Section~\ref{sec: model} introduces the model. Section~\ref{sec: 2 resources} studies games with two resources. Section~\ref{sec: counterexample} presents the nonexistence results for singleton games with more than two resources. Section~\ref{sec: asympt} establishes the existence of approximate equilibria in large games. In each of the Sections  \ref{sec: 2 resources}, \ref{sec: counterexample}, \ref{sec: asympt} we first consider utility-maximization games, then cost-minimization games, and finally, provide a discussion of the results.
Section~\ref{sec: conclusion} concludes. Omitted proofs are collected in the Appendix.

\section{Model}\label{sec: model}
We consider congestion games where each player's payoff (utility or costs) is scaled by her weight and this weight may be resource-dependent (RDWS games). 
Namely, we consider congestion games with a finite set $N$ of players (with $|N|=n\geq 1$) and a finite set $R$ of resources (with $|R|\geq 1$). Player $i$'s set of strategies is $S_i\subset  2^R$; each player chooses a nonempty subset of resources from a certain nonempty list of subsets available to her. Without loss of generality, we assume that for every resource $r\in R$, there is a player $i$ and her strategy $s_i$ such that $r\in s_i$.
Each player $i$ is endowed with a vector of strictly positive weights $\bm w_i\in\mathbb{R}^{|R|}_{>0}$, where the entry $w_{ir}$ is player $i$'s weight at the resource $r$.\footnote{For many (but not all) utility functions and for all cost functions, we can extend the games under consideration to nonnegative weights by continuity.
} The weights $w_{ir}$ are analogous to ``demands" in \cite{harks2016congestion}. All players' weights form a matrix $W=(w_{ir})_{i\in N, r\in R}$.

In a utility-maximization RDWS game $\Gamma^U$, every resource $r\in R$ is endowed with a function $f_r(x)$ reflecting the effects of congestion at the resource. Denote by $\ell_r(\bm s)$ the load at the resource $r$ under strategy profile $\bm s$: $\ell_r(\bm s)=\sum_{j: r\in s_j}w_{jr}$. The utility of player $i$ at resource $r$ is $w_{ir}f_r(\ell_r(\bm s))$, and the total utility of a player is the sum of her utilities from the chosen resources, given the choices of other players:
\begin{equation}\label{big utility}
U_i(s_i,\bm s_{-i})=\sum_{r\in s_i}w_{ir}f_r\left(\ell_r(\bm s)\right).   
\end{equation}
Thus, the utility at each resource is scaled by the player's weight there; hence the qualifier ``weight-scaled". 
Throughout the paper, we impose the following standing assumption on the functions $f_r(x)$.
\begin{assumption}\label{sa_utility}
For every resource $r\in R$, the function $f_r(x)$ is  $\mathbb{R}_{>0}\to \mathbb{R}_{>0}$, continuous, and strictly decreasing.   
\end{assumption}

Let $\mathcal{G}^U$ be the set of all utility-maximization RDWS games $\Gamma^U$ in which the functions $f_r$ satisfy Standing Assumption~\ref{sa_utility}. A strategy profile $\bm s^*$ is a pure Nash Equilibrium (PNE) of $\Gamma^U$ if $U_i(s_i^*, \bm s^*_{-i})\geq U_i(s', \bm s^*_{-i})$ for every player $i$ and every $s'\in S_i$. 

In a cost-minimization game $\Gamma^C$, each resource is endowed with a cost function $c_r(x)$, and the total cost of player $i$ under a strategy profile $\bm s$ is
\begin{equation}\label{big costs}
C_i(s_i,\bm s_{-i})=\sum_{r\in s_i}w_{ir}c_r\left(\ell_r(\bm s)\right)    
\end{equation}

The corresponding standing assumption on cost functions is as follows.
\begin{assumption}\label{sa_costs}
For every resource $r\in R$, the function $c_r(x)$ is  $\mathbb{R}_{>0}\to \mathbb{R}_{>0}$, continuous, and strictly increasing.
\end{assumption}

Let $\mathcal{G}^C$ be the set of all cost-minimization RDWS games $\Gamma^C$ in which the functions $c_r$ satisfy Standing Assumption~\ref{sa_costs}. A strategy profile $\bm s^*$ is a PNE of $\Gamma^C$ if $C_i(s_i^*, \bm s^*_{-i})\leq C_i(s', \bm s^*_{-i})$ for every player $i$ and every $s'\in S_i$.

Clearly, had we imposed only the respective monotonicity of $f_r$ and $c_r$, the games of cost minimization and the games of utility maximization would be equivalent: for every cost-minimization game $\Gamma^C$ with cost functions $(c_r)_{r\in R}$, the utility-maximization game $\Gamma^U$ with the same sets of strategies and $f_r(x):=-c_r(x)$ would be strategically equivalent\footnote{By strategic equivalence, we mean strict isomorphism in the sense of \cite{BILO202397}.} to $\Gamma^C$, and they would have the same set of PNE. However, given the positivity of $c_r$, this would violate the positivity of $f_r$ that we also impose. We use the positivity of $f_r$ and $c_r$ extensively in our proofs; under the positivity, the results for cost-minimization games are different from those for utility-maximization games because a positive $c_r$ corresponds to a \emph{negative} $f_r$, and vice versa.\footnote{\label{foot: transformations}One could also try to build a positivity-preserving bijection by setting $f_r(x):=a-c_r(x)$ where the number $a$ is sufficiently large, but this would break the strategic equivalence even for singleton games due to the scaling of $a$ by resource-dependent weights.
For singleton games, strategic equivalence and positivity can both be
preserved by setting $C_i := 1/U_i$. However, the resulting cost of player $i$
at resource $r$ is $(1/w_{ir})\,c_r(\ell_r)$ with $c_r := 1/f_r$: it is scaled
by the reciprocal of the player's weight rather than by the weight itself, so
the transformed game is not an RDWS game. For
non-singleton games, $1/U_i$ is not even a sum of costs over resources, while performing the transformation $c_r:=1/f_r$ resource-by-resource again breaks strategic equivalence.
}

A special sub-class of the RDWS games are the \emph{singleton games with universal availability} where for every player $i$, $S_i=\{\{1\},\{2\},\ldots, \{|R|\}\}$, so that every player is allowed to choose only one resource at a time, and every resource is available to every player. Let $\mathcal{G}^U_s\subset \mathcal{G}^U$ and $\mathcal{G}^C_s\subset \mathcal{G}^C$ be the sets of singleton RDWS games with universal availability where the functions $f_r$ (resp., $c_r$) satisfy Standing Assumption \ref{sa_utility} (resp., \ref{sa_costs}).

\section{Games with two resources}\label{sec: 2 resources}
Theorem 3 in \cite{harks2016congestion} implies that in our class of cost-minimization games, one cannot ensure the existence of PNE for every set $R$, every weight matrix and every combination of strategy sets $S_i$ unless all cost functions $c_r$ are affine.\footnote{For affine $c_r$ or $f_r$, the game admits an exact potential given in \cite{harks2011characterizing}.} One may check that this conclusion extends to utility-maximization games in $\mathcal{G}^U$. In this section, we show that when there are only two resources, the situation changes dramatically. 

Namely, we show in Theorem~\ref{thm: cost-minimization 2 resources} below that when $|R|=2$, every cost-minimization game (with cost functions satisfying our Standing Assumption~\ref{sa_costs}) has a PNE. Before that, we show that for utility-maximization games, the situation is more nuanced. While a PNE does not necessarily exist for arbitrary functions $f_r$ satisfying our Standing Assumption~\ref{sa_utility}, we show in Theorem~\ref{thm: PNE utility 2 resources} that it exists whenever a player's utility at every resource $r$ is nondecreasing in her own weight.
\begin{definition}\label{def:owm}
A game $\Gamma^U \in \mathcal{G}^U$ satisfies \emph{own-weight monotonicity of
utility} if, for every $r \in R$ and every $z \ge 0$, the function
$w \mapsto w f_r(z + w)$ is nondecreasing on $(0, \infty)$.
\end{definition}
Own-weight monotonicity of utility is satisfied when the functions $f_r(x)$ decrease weakly slower than $1/x$. For example, it holds in the resource allocation game where $f_r(x)=\mu_r/x$ and in the habitat selection game of \cite{brown1998game}, described in \cite{milchtaich2009weighted}, where $f_r(x)=(1-\exp(-x))\mu_r/x$. In the output-division interpretation described in the introduction, it is implied by the output $y_r(x)$ being nondecreasing.

For our argument, we do not construct a potential function. In fact, we show that even singleton RDWS games with two resources need not possess the finite improvement property (and finite best reply property),\footnote{A sequence of strategy profiles is an \emph{improvement path} if
each profile differs from the previous one in the strategy of exactly one
player, and this player's payoff is strictly higher (respectively, her cost is
strictly lower) than before. A game has the \emph{finite improvement property}
(FIP) if every improvement path is finite \citep{monderer1996potential}, and
the \emph{finite best-reply property} (FBRP) if every improvement path in which
each deviating player switches to a best reply is finite
\citep{milchtaich1996congestion}.} even when own-weight monotonicity assumption is satisfied in the utility case. In other words, the dynamics of players' best replies may cycle. By \citet{monderer1996potential}, a finite game without the finite improvement property does not admit even a generalized ordinal potential, and we need to use another method.\footnote{In particular, the lack of FIP implies that the lexicographic argument \citep{fotakis2002structure,even2003convergence,harks2013strong} cannot be used in the singleton case.}

To establish equilibrium existence, we employ a certain algorithm which is shown to always terminate in the costs case and under own-weight monotonicity in the utility case. 
In the proof, we first consider games where all players' strategies are singletons and both resources (henceforth called $A$ and $B$) are available to all of them (games in $\mathcal{G}^U_s$ and $\mathcal{G}^C_s$). We then extend the result to all of  $\mathcal{G}^U$ and  $\mathcal{G}^C$  by analyzing players with other strategy sets and showing that they do not interfere with the algorithm.

Our algorithm is similar (but not identical) to the one used in Theorem 3 in \cite{gusev2024existence} to establish the existence of PNE in the resource allocation game (i.e., a game with $f_r(x)=\mu_r/x$) with two resources. That algorithm starts with an arbitrary strategy profile and at each \emph{step} considers a direction $A\to B$ or $B\to A$ (alternating between them). If the current step's direction is $A\to B$, the algorithm approaches the players at $A$ in the decreasing order of $w_{iB}/w_{iA}$ and moves a player to $B$ if this move is profitable to her given the current situation. When the algorithm has considered all players at $A$ in this way, it proceeds to the next step where the direction will be $B\to A$ and the players will be considered in the decreasing order of $w_{iA}/w_{iB}$ instead. \cite{gusev2024existence} show that this procedure is acyclic for the resource allocation game and therefore must terminate; in the final profile, there are no profitable moves so it is a PNE. We add a seemingly minor but important tweak: we start the process not from an arbitrary strategy profile but from a strategy profile where all players choose the same resource. This allows us to show not only the acyclicity of the process, but an explicit monotonicity along it: the total weight (at both resources) of players moving in each $A\to B$ or $B\to A$ step must decrease. This yields a more direct proof of termination and enables the generalization from the resource allocation game in \cite{gusev2024existence} to the full nonparametric class of games we study here.

The pseudo-code for our algorithm is given in Algorithm~\ref{algo}. The ``prescribed order" is the opposite in the utility and costs cases (see the full specification in the proofs below).
To analyze the behavior of the algorithm, we define a strict partial order on the set $2^N$.
\begin{definition}
    For two sets of players $I \in 2^N$ and $J \in 2^N$, we say $I \succ J$ if the inequalities  $\sum_{i \in I} w_{iA} > \sum_{i \in J} w_{iA}$ and $\sum_{i \in I} w_{iB} > \sum_{i \in J} w_{iB}$ both hold.

\end{definition}

\begin{algorithm}[htbp]
\caption{Alternating improvement algorithm}\label{algo}
\begin{algorithmic}[1]
    \State Start with the prescribed initial allocation
    \State Select the starting resource
    \Repeat
        \For{each player at the current resource,
             in the prescribed order}
            \If{moving to the other resource is strictly beneficial}
                \State Move the player to the other resource
                \State Update the total weights of both resources
            \EndIf
        \EndFor
        \State Switch to the other resource
    \Until{no player moves in two consecutive steps}
    \State \Return the resulting allocation
\end{algorithmic}
\end{algorithm}

It is not hard to see that this relation is anti-reflexive, asymmetric, and transitive, so it is a strict partial order. 
We establish that in the course of our algorithm, the set of players who change their resource decreases in this order at each step. The set of players cannot decrease indefinitely as the set $2^N$ is finite, and thus the process should stop.

\subsection{Utility-maximization games}
Before establishing the existence of PNE in the utility case under own-weight monotonicity, we show that without it, a PNE may not exist even in singleton games with two resources. Thus, mere monotonicity of $f_r$ is not sufficient in the utility case.

\begin{proposition}\label{prop:two-resources-no-pne}
There exists a game $\Gamma^U\in\mathcal{G}_s^U$ with five players and two resources that has no PNE.
\end{proposition}

The example in the proof of Proposition~\ref{prop:two-resources-no-pne} (which is in Appendix~\ref{app: two-resources-no-pne}) features functions $f_r$ of the form 
$f_r(x)=1+k_{1,r}/(1+\exp(k_{2,r}x+k_{3,r}))$. Such functions indeed violate the monotonicity of a player's utility in her own weight: one may check that the utility first increases in own weight and then starts to decrease. 

Our result for the utility case states that whenever the own-weight monotonicity assumption \emph{is} satisfied, a PNE always exists. 

\begin{theorem}\label{thm: PNE utility 2 resources}
    Every game $\Gamma^U \in \mathcal{G}^U$ with two resources satisfying own-weight monotonicity of utility has a PNE.
\end{theorem}

\begin{proof}
In the utility case, we run the version of Algorithm~\ref{algo} that considers players in \textbf{decreasing} order of the ratio $w_{ir'}/{w_{ir}}$, where $r$ is the current resource and $r'$ is the other one (ties are broken according to a fixed arbitrary order when $r=A$ and its reverse when $r=B$). We start from a strategy profile where all players are at $A$ (starting from the one where all players are at $B$ would yield the same proof).

First, we prove the following key Lemma.
\begin{lemma}{\label{dominance lemma}}
    Suppose at some step player $p$ does not want to change her resource. Let $I$ be the set of all players who are considered after $p$ at this step and who change their resource. Then, $\{p\} \succ I$. 
\end{lemma}

\begin{proof}
Without loss of generality, suppose the current resource is $A$.

Let $l$ be the last player in $I$ to move. Write
\[
    \alpha=\sum_{i\in I}w_{iA},
    \qquad
    \beta=\sum_{i\in I}w_{iB},
    \qquad
    q_i=\frac{w_{iB}}{w_{iA}}.
\]
Let $a$ and $b$ be the total weights at $A$ and $B$,
respectively, when $p$ is considered. By the prescribed
consideration order,  $q_p\ge q_i\ge q_l > 0$ for every $i\in I.$

To establish that $\{p\} \succ I$, we need to show that $w_{pB}>\beta$ and $w_{pA}>\alpha$. We do this in turn.

\noindent\textbf{(i) Weights at $B$.}
Since $p$ does not move,
\begin{equation}\label{eq:f-stays}
    w_{pA}f_A(a)
    \ge w_{pB}f_B(b+w_{pB}).
\end{equation}
Since $l$ moves after all other players in $I$,
\begin{equation}\label{eq:l-moves}
    w_{lA}f_A(a-\alpha+w_{lA})
    < w_{lB}f_B(b+\beta).
\end{equation}
Now, we have 
\[
    q_lf_B(b+w_{pB})
    \le q_pf_B(b+w_{pB})
    \le f_A(a)
    \le f_A(a-\alpha+w_{lA})
    < q_lf_B(b+\beta),
\]
where the first inequality is from the prescribed order and the positivity of $f_B$, the second is from \eqref{eq:f-stays}, the third is from the monotonicity of $f_A$, the fourth is from \eqref{eq:l-moves}.
Thus, given that $q_l>0$,
\[
    f_B(b+w_{pB})<f_B(b+\beta).
\]Since $f_B$ is decreasing, it follows that
\begin{equation}\label{eq:B-dominance}
    w_{pB}>\beta.
\end{equation}

\noindent\textbf{(ii) Weights at $A$.}
The prescribed order gives
\[
    \beta=\sum_{i\in I}q_iw_{iA}\ge q_l\alpha.
\]
Together with \eqref{eq:l-moves} and the positivity of $f_B$ again, this implies
\[\beta f_B(b+\beta)
    \ge \alpha q_lf_B(b+\beta)
    > \alpha f_A(a-\alpha+w_{lA})
    \ge \alpha f_A(a).\]
Also, by \eqref{eq:B-dominance} and own-weight monotonicity,
$w_{pB}f_B(b+w_{pB}) \ge \beta f_B(b+\beta).$

Combining these inequalities with \eqref{eq:f-stays},
we obtain
\[
    w_{pA}f_A(a)
    \ge w_{pB}f_B(b+w_{pB})
    \ge \beta f_B(b+\beta)
    > \alpha f_A(a).
\]
Thus, $w_{pA}>\alpha$.
Combining it with \eqref{eq:B-dominance}, we get $\{p\}\succ I$, as desired.
\end{proof}

Let $I_t$ denote the set of players moving at step $t$,
and let $l_t$ be the last of them.\footnote{Throughout the proof, we assume that $I_t \ne \emptyset$, otherwise it immediately follows that we have reached a PNE. Steps $t$ and $t+1$ are exactly two consecutive steps such that no player moves. (Players who refused to move at step $t-1$ do not want to move at step $t+1$, since the load at their resource is weakly less at step $t+1$.)}
We show that
\begin{equation}\label{key_ineq}
    I_{t+1}\prec\{l_t\}\preceq I_t.
\end{equation}
Here, the second inequality $\preceq$ is understood as $=$
when $I_t=\{l_t\}$ and as $\prec$ otherwise. \eqref{key_ineq} implies that the algorithm must terminate because the set of players is finite and thus $I_{t}$ cannot decrease in the order $\prec$ indefinitely.

We establish \eqref{key_ineq} by induction with respect to $t$.

\textbf{Base.} 
We need to show that
    $I_2\prec\{l_1\}\preceq I_1$.
$l_1$ has the smallest ratio $w_{ir'}/{w_{ir}}$ of all players who moved to the resource $r'$ at the first step. Recall that we started at the profile where every player was at $r$; thus, after step 1, there is no player at $r'$ apart from the players who moved there at step 1. It follows that at step 2, $l_1$ has the biggest ratio $w_{ir}/{w_{ir'}}$ among players at $r'$ and makes the decision first. She does not want to return, as she is the last player who moved at the previous step and the first player to make the decision at the current step. Now applying Lemma~\ref{dominance lemma} (with $l_1$ in the role of $p$ and $I_2$ in the role of $I$), we get $I_2\prec \{l_1\}$. $\{l_1\}\preceq I_1$ follows from $l_1\in I_1$. 

\textbf{Induction Step}. Now suppose the argument has been established through
step $t$. In particular,
\[
    I_t\prec\{l_{t-1}\}\preceq I_{t-1}
\]

Let $r$ be the resource examined in step $t+1$. Consider a player $i$ preceding $l_t$ in that step. Since $l_t$ has the smallest ratio $w_{ir}/w_{ir'}$ of all players who moved from the resource $r'$, $i$ was at $r$ at step $t$ and hence did not move at step $t-1$. Let $J_{t-1}\subseteq I_{t-1}$ consist of the players
moving after $i$ at step $t-1$. In order to prove that $i$ is unwilling to move, we show that $l_{t-1}\in J_{t-1}$.

At step $t$, no player considered before $l_{t-1}$
moves: for $t=2$, $l_1$ is considered first;
otherwise, this follows from the preceding induction step.
Since $l_{t-1}\notin I_t$, the last mover $l_t$
is considered after $l_{t-1}$.
Players at step $t$ are considered in decreasing
order of $w_{jr}/w_{jr'}$, whereas at step $t+1$
they are considered in increasing order of this ratio.
Since $i$ is considered before $l_t$ at step $t+1$,
we obtain
\[
    \frac{w_{ir}}{w_{ir'}}
    \le \frac{w_{l_t r}}{w_{l_t r'}}
    \le \frac{w_{l_{t-1}r}}{w_{l_{t-1}r'}}.
\]
At step $t-1$, players are also considered in increasing
order of this ratio. Hence $i$ is considered before
$l_{t-1}$, with the same conclusion for equal ratios
by the prescribed tie-breaking rule.
Thus, $l_{t-1}\in J_{t-1}$. 

Let $a,b$ be the total weights at $r,r'$ at the moment
when $i$ refused to move at step $t-1$, and let $a',b'$ be their total weights at the beginning of step $t+1$. By the induction hypothesis,
\[
\begin{aligned}
    a'
    & =  a-\sum_{j\in J_{t-1}}w_{jr}
        +\sum_{j\in I_{t}}w_{jr} \le a - w_{l_{t-1}r} + \sum_{j\in I_{t}}w_{jr} <a,\\
    b'
    & = b + \sum_{j\in J_{t-1}}w_{jr'}
        - \sum_{j\in I_{t}}w_{jr'} \ge b + w_{l_{t-1}r'} - \sum_{j\in I_{t}}w_{jr'}>b.
\end{aligned}
\]
Since $i$ previously declined to move,
\[w_{ir}f_r(a')> w_{ir}f_r(a)\ge w_{ir'}f_{r'}(b+w_{ir'})>w_{ir'}f_{r'}(b'+w_{ir'}).\]
Therefore, every player preceding $l_t$ is unwilling
to move at the beginning of the step. She does not want to return either, since she was the last mover at step $t$.

Applying Lemma~\ref{dominance lemma} with $p=l_t$ yields
\[
    I_{t+1}\prec\{l_t\}\preceq I_t,
\]
completing the induction.

An infinite execution would therefore produce
a strictly decreasing chain
\[I_1\succ I_2\succ I_3\succ\cdots,\]
which is impossible, completing the proof for games in $\mathcal{G}^U_s$.

Now we extend the argument to every game in $\mathcal{G}^U$.
If a player has the strategy $\{A,B\}$, it is strictly
dominant, since the payoff at each resource is strictly
positive. We fix the choices of these players and of
those with only one available strategy before running
the algorithm.

All remaining players choose between $\{A\}$ and $\{B\}$.
For these players, we run the algorithm, taking into
account the initial weights contributed by the fixed
players. Since the fixed players have no profitable
deviations, the resulting profile is a PNE of the
original game. This completes the proof of
Theorem~\ref{thm: PNE utility 2 resources}.
\end{proof}

Theorem~\ref{thm: PNE utility 2 resources} proves that there exists a PNE but leaves open the question of whether games in $\mathcal{G}^U_s$ with two resources and own-weight monotonicity of utility have the finite improvement property (FIP). As we mentioned above, we answer this question in the negative. Because every player in such a game has only two strategies, every improving deviation is a best reply, and the game does not have the finite best-reply property (FBRP) either.

\begin{proposition}\label{prop:utility-no-fip}
There exists a game $\Gamma^U\in\mathcal{G}_s^U$
with five players and two resources, satisfying own-weight monotonicity of utility, that has neither the finite improvement property nor the finite best-reply property.
\end{proposition}
The proof of Proposition~\ref{prop:utility-no-fip} is in the Appendix~\ref{app: utility-no-fip}. Even though the game in the proof of Proposition~\ref{prop:utility-no-fip} does not have FIP, it still has a PNE which is guaranteed to exist by Theorem~\ref{thm: PNE utility 2 resources}.
In Section~\ref{sec: disc 5}, we will observe a similar phenomenon for approximate PNE and FIP:\footnote{Recall from the introduction that a
$(1+\varepsilon)$-PNE is a profile of
strategies such that no player can increase utility (decrease costs) by more than a
factor of $1+\varepsilon$, deviating unilaterally. $(1+\varepsilon)$-FIP holds if any improvement path along with each player increases her utility (decreases costs) by more than a factor of $(1+\varepsilon)$, is finite.} a game will have a $(1+\varepsilon)$-PNE by our Theorem~\ref{costs non-singleton} but will fail to have $(1+\varepsilon)$-FIP.

\subsection{Cost-minimization games} 
In the previous section, we have seen that a PNE need not exist in the utility case even with two resources unless own-weight monotonicity is imposed. A condition analogous to own-weight monotonicity in the costs case would be that the costs at a resource are \emph{decreasing} in own weight (moving in opposite directions when own weight and other players' total weight change). Clearly, this is impossible under Standing Assumption~\ref{sa_costs}. However, our next result establishes that in the costs case, no condition beyond Standing Assumption~\ref{sa_costs}
is in fact needed to ensure the existence of PNE with two resources. The step (ii) in the key Lemma~\ref{dominance lemma}, which uses own-weight monotonicity in the utility case, becomes almost trivial in the costs case, becoming a consequence of the reversed order of player consideration by the algorithm. 

\begin{theorem}\label{thm: cost-minimization 2 resources}
    Every game $\Gamma^C \in \mathcal{G}^C$ with two resources has a PNE.
\end{theorem}

\begin{proof}
In the cost case, we run the version of Algorithm~\ref{algo} that considers players in the \textbf{increasing} order of the ratio $w_{ir'}/w_{ir}$, where $r$ is the current resource and $r'$ is the other one. The tie-breaking rule and starting strategy profile are the same as in the utility case.

The statement of Lemma~\ref{dominance lemma} carries over verbatim, but its proof is slightly different. We use the notation from that proof and suppose that the current resource is $A$. By the prescribed consideration order, $0 < q_p\le q_i\le q_l$ for every $i\in I$.

\noindent\textbf{(i) Weights at $B$.}
The inequalities in part~(i) of the utility proof hold with all inequality signs reversed and $f_A,f_B$ replaced by $c_A,c_B$. Since $c_B$ is increasing, we again obtain $w_{pB}>\beta$.

\noindent\textbf{(ii) Weights at $A$.}
The prescribed order gives
\[
    \beta=\sum_{i\in I}q_iw_{iA}\ge q_p\alpha.
\]
Together with $w_{pB}>\beta$, this implies
\[
    w_{pB}>\beta\ge q_p\alpha
    =\frac{w_{pB}}{w_{pA}}\alpha.
\]
After rearranging, $w_{pA}>\alpha$.
Combining it with $w_{pB}>\beta$, we get $\{p\}\succ I$, as desired.

In the costs case, the consideration order allows us
to deduce $w_{pA}>\alpha$ directly from $w_{pB}>\beta$.
In the utility case, the order should be reversed to establish part (i), as players maximize their payoff rather than minimize costs, and this
implication in part (ii) no longer follows from the weight ratios
alone; own-weight monotonicity provides the additional
comparison needed in part~(ii).

The termination argument also carries over verbatim, except that the inequality signs must be reversed when showing that players preceding $l_t$ at step $t+1$ are unwilling to move. In the cost case, the corresponding comparison is
\[
    w_{ir}c_r(a')<w_{ir}c_r(a)
    \le w_{ir'}c_{r'}(b+w_{ir'})
    <w_{ir'}c_{r'}(b'+w_{ir'}).
\]
The rest of the induction is unchanged and yields $I_{t+1}\prec\{l_t\}\preceq I_t.$

Thus, the algorithm terminates, completing the proof for games in $\mathcal{G}^C_s$.

Now we extend the argument to every two-resource game in $\mathcal{G}^C$.
Since costs are strictly positive, the strategy $\{A,B\}$ is strictly dominated whenever a singleton strategy is available. After discarding these strictly dominated strategies, we fix the choices of players with only one remaining strategy. All other players choose between $\{A\}$ and $\{B\}$. For these players, we run the algorithm taking into account the initial weights contributed by the fixed players. The resulting profile is a PNE of the original game. 
\end{proof}

We also provide an example showing that games in $\mathcal{G}_s^C$ with two resources do not, in general, satisfy FIP even though they are more conducive to the existence of a PNE than two-resource games in $\mathcal{G}_s^U$. The proof of the following proposition is in the Appendix~\ref{app: cost-no-fip}.

\begin{proposition}\label{prop:cost-no-fip}
There exists a game $\Gamma^C\in\mathcal{G}_s^C$
with five players and two resources that has neither the finite improvement property nor the finite best-reply property.
\end{proposition}

\subsection{Discussion}

\paragraph{Why the proof from \cite{milchtaich1996congestion} does not work.} 
The two-resource case is also special in \cite{milchtaich1996congestion}, who shows that FIP holds (and therefore, PNE always exists) in two-resource singleton weighted congestion games with player-specific payoff functions and resource-independent weights. (This result does not extend to more than two resources.) Since the examples from our Propositions~\ref{prop:two-resources-no-pne} and \ref{prop:utility-no-fip} can be recast as ones with player-specific payoff functions and resource-dependent weights,\footnote{Define $u_{ir}(\ell_r(\bm s)):=w_{ir}f_r(\ell_r(\bm s))$.} they show that the two-resource result from \cite{milchtaich1996congestion} cannot be extended to games with resource-dependent weights. The proof in \cite{milchtaich1996congestion} rests on the following observation: if a cycle exists, then there is a player $i$ after whose move to resource $B$ the load there becomes maximal. Since the weights are resource-independent; exactly at this moment the load at the resource $A$ becomes minimal. It follows that at any other moment in the cycle, the situation at $B$ will only be better and at $A$ worse, so $i$ will not want to go back, which contradicts the existence of a cycle. With resource-dependent weights, the maximality of load at $B$ does not imply the minimality of load at $A$, and the argument breaks. 
Instead, in two-resource RDWS games we use a significantly different argument to establish the existence of a PNE, and this existence is not due to FIP, which, as we show, in general fails in this class of games. 

\paragraph{Number of steps and moves of the algorithm.} Although improvement dynamics
may cycle in two-resource RDWS games, the alternating process of
Algorithm~\ref{algo} stops quickly. Recall that a step of the algorithm is one pass
over the players at the current resource. By \eqref{key_ineq},
$\{l_{t+1}\}\preceq I_{t+1}\prec\{l_t\}$, so the last movers
$l_1,l_2,\dots$ are distinct players. Hence at most $|N|=n$ steps contain a
move; since each step contains at most $n$ individual player
moves, the total number of moves is at most $n^2$, in both the utility and costs case. Overall, the algorithm stops after at most $n+2$ steps:
after the moves end, the algorithm also performs two steps without moves that check that no player wants to move in either direction.

\section{Singleton games with more than two resources}\label{sec: counterexample}
The disequilibrium constructions involved in Theorem 3 of \cite{harks2016congestion} use non-singleton strategies; this leaves open the question of whether a PNE always exists in singleton games with weight-scaled payoffs.\footnote{As follows from Table~\ref{tab: summary}, if weights are resource-independent, singleton games are much better behaved than general games. 
} In this section, we show that in general, a PNE does not exist in singleton cost-minimization games (with universal availability) and in utility-maximization games even under the assumption own-weight monotonicity that has proved useful in the two-resource case above. Our example for the latter observation is an instance of the resource-allocation game. Universal existence of PNE for that game has been conjectured in \cite{gusev2024existence}; we thus provide a counterexample to this conjecture. 

\subsection{Utility-maximization games}
\begin{proposition}\label{prop:four-resources-no-pne}
There exists a game $\Gamma^U\in\mathcal{G}_s^U$ with
six players and four resources, and
$f_r(x)=\mu_r/x$, $\mu_r>0$, that has no PNE.
\end{proposition}

\begin{figure}[h!]
    \centering
    \begin{tikzpicture}[
    scale = 1,
    resource/.style={circle,draw=black!55,fill=white,
                     minimum size=10mm,inner sep=0pt,font=\large},
    move/.style={-{Stealth[length=2.7mm,width=2mm]},line width=1pt},
    move label/.style={font=\small,text=black,fill=white,inner sep=1.5pt},
    p1/.style={draw=blue!75!black},
    p2/.style={draw=orange!90!black},
    p3/.style={draw=green!50!black},
    p4/.style={draw=violet},
    p5/.style={draw=red!75!black}
]
\node[resource] (A) at (-4,0) {$A$};
\node[resource] (B) at (0,3)  {$B$};
\node[resource] (C) at (4,0)  {$C$};
\node[resource] (D) at (0,-3) {$D$};

\draw[move,p1] (A) to[bend left=12]
    node[move label,midway,above] {5} (B);
\draw[move,p1] (B) to[bend left=12]
    node[move label,midway,above] {9} (A);

\draw[move,p2] (C) to[bend left=12]
    node[move label,midway,above] {7} (D);
\draw[move,p2] (D) to[bend left=12]
    node[move label,midway,above] {11} (C);

\draw[move,p3] (D) .. controls (-1.9,-1.3) and (-1.9,1.3) ..
    node[move label,midway,above] {2} (B);
\draw[move,p3] (B) to[bend left=12]
    node[move label,midway,above] {6} (C);
\draw[move,p3] (C) to[bend left=12]
    node[move label,midway,above] {10} (B);
\draw[move,p3] (B) .. controls (-0.65,1.3) and (-0.65,-1.3) ..
    node[move label,midway,above] {12} (D);

\draw[move,p4] (B) .. controls (0.65,1.3) and (0.65,-1.3) ..
    node[move label,midway,above] {3} (D);
\draw[move,p4] (D) .. controls (1.9,-1.3) and (1.9,1.3) ..
    node[move label,midway,above] {8} (B);

\draw[move,p5] (A) to[bend left=12]
    node[move label,midway,above] {1} (D);
\draw[move,p5] (D) to[bend left=12]
    node[move label,midway,above] {4} (A);

\foreach \i/\x in {1/-4.4,2/-2.4,3/-0.4,4/1.6,5/3.6}{
    \draw[p\i,line width=1.3pt] (\x,-4) -- ++(0.4,0);
    \node[anchor=west,font=\small] at (\x+0.48,-4) {player \i};
}
\end{tikzpicture}
    \caption{Cycle of profitable deviations in the proof of Proposition~\ref{prop:four-resources-no-pne}. The numbers on arcs show the order of the moves in the cycle. Each node is named by the resource it represents. The initial profile is (A, C, D, B, A, C).}
    \label{fig: no NE utility}
\end{figure}
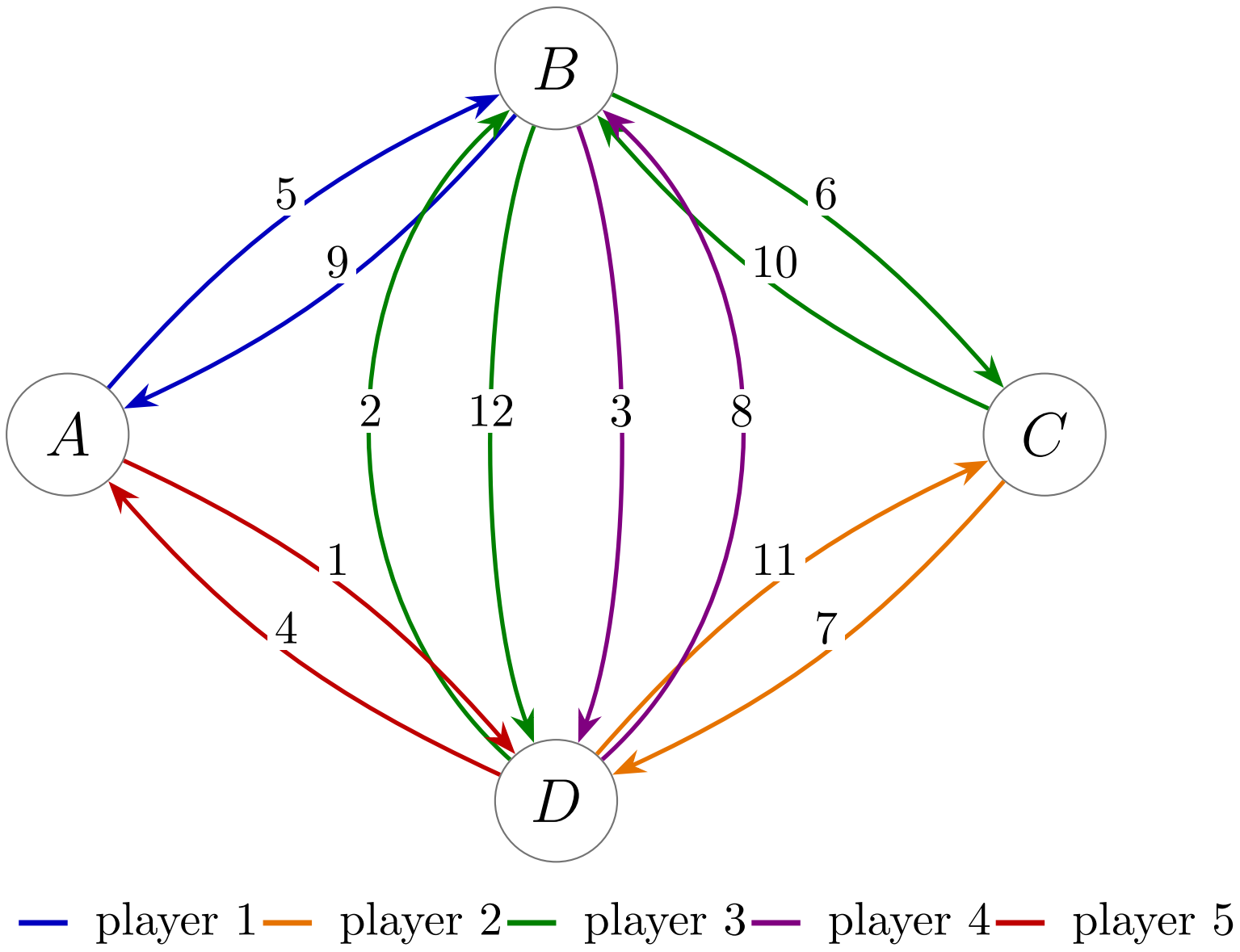

We give the proof, which contains a concrete example of such a game, in Appendix~\ref{app: utility 4}. The proof proceeds by successively restricting the players' possible choices in a hypothetical equilibrium, until the remaining configurations lead to a contradiction. The conflicting incentives underlying this argument are illustrated by the cycle of profitable deviations in Figure~\ref{fig: no NE utility}. 

\subsection{Cost-minimization games}\label{sec: costs 4}
Proposition~\ref{prop:four-resources-no-pne} establishes that, in general, a PNE need not exist in games $\Gamma^U_s\in \mathcal{G}_s^U$. 
In Section~\ref{sec: 2 resources}, we have seen that with two resources, games in $\mathcal{G}_s^C$ are better behaved than games in $\mathcal{G}_s^U$ existence-wise. Given this, it is not entirely obvious that the negative result in Proposition~\ref{prop:four-resources-no-pne} extends to cost-minimization games. The next proposition shows that, in fact, it does.
 
\begin{proposition}\label{prop: no NE costs 4}
There exists a game $\Gamma^C\in \mathcal{G}^C_s$ with four players and four resources that has no PNE.
\end{proposition}

\begin{figure}[h!]
    \centering
  \begin{tikzpicture}[
    scale=1,
    resource/.style={circle,draw=black!55,fill=white,
                     minimum size=10mm,inner sep=0pt,font=\large},
    move/.style={-{Stealth[length=2.7mm,width=2mm]},line width=1pt},
    move label/.style={font=\small,text=black,fill=white,inner sep=1.5pt},
    p1/.style={draw=blue!75!black},
    p2/.style={draw=orange!90!black},
    p3/.style={draw=green!50!black},
    p4/.style={draw=violet}
]
\node[resource] (A) at (-4,0) {$A$};
\node[resource] (B) at (0,3)  {$B$};
\node[resource] (C) at (4,0)  {$C$};
\node[resource] (D) at (0,-3) {$D$};

\draw[move,p1] (A) to[bend left=12]
    node[move label,midway,above] {2} (B);
\draw[move,p1] (B) to[bend left=12]
    node[move label,midway,above] {6} (A);

\draw[move,p2] (D) to[bend left=12]
    node[move label,midway,above] {4} (C);
\draw[move,p2] (C) to[bend left=12]
    node[move label,midway,above] {8} (D);

\draw[move,p3] (B) to[bend left=12]
    node[move label,midway,above] {1} (C);
\draw[move,p3] (C) to[bend left=12]
    node[move label,midway,above] {5} (B);

\draw[move,p4] (B) .. controls (-0.9,1.3) and (-0.9,-1.3) ..
    node[move label,midway,above] {3} (D);
\draw[move,p4] (D) .. controls (0.9,-1.3) and (0.9,1.3) ..
    node[move label,midway,above] {7} (B);

\foreach \i/\x in {1/-3.4,2/-1.4,3/0.6,4/2.6}{
    \draw[p\i,line width=1.3pt] (\x,-4) -- ++(0.4,0);
    \node[anchor=west,font=\small] at (\x+0.48,-4) {player \i};
}
\end{tikzpicture}
    \caption{Cycle of profitable deviations in the proof of Proposition~\ref{prop: no NE costs 4}. The numbers on arcs show the order of the moves in the cycle. Each node is named by the resource it represents. The initial profile is (A, D, B, B).}
    \label{fig: no NE costs}
\end{figure}
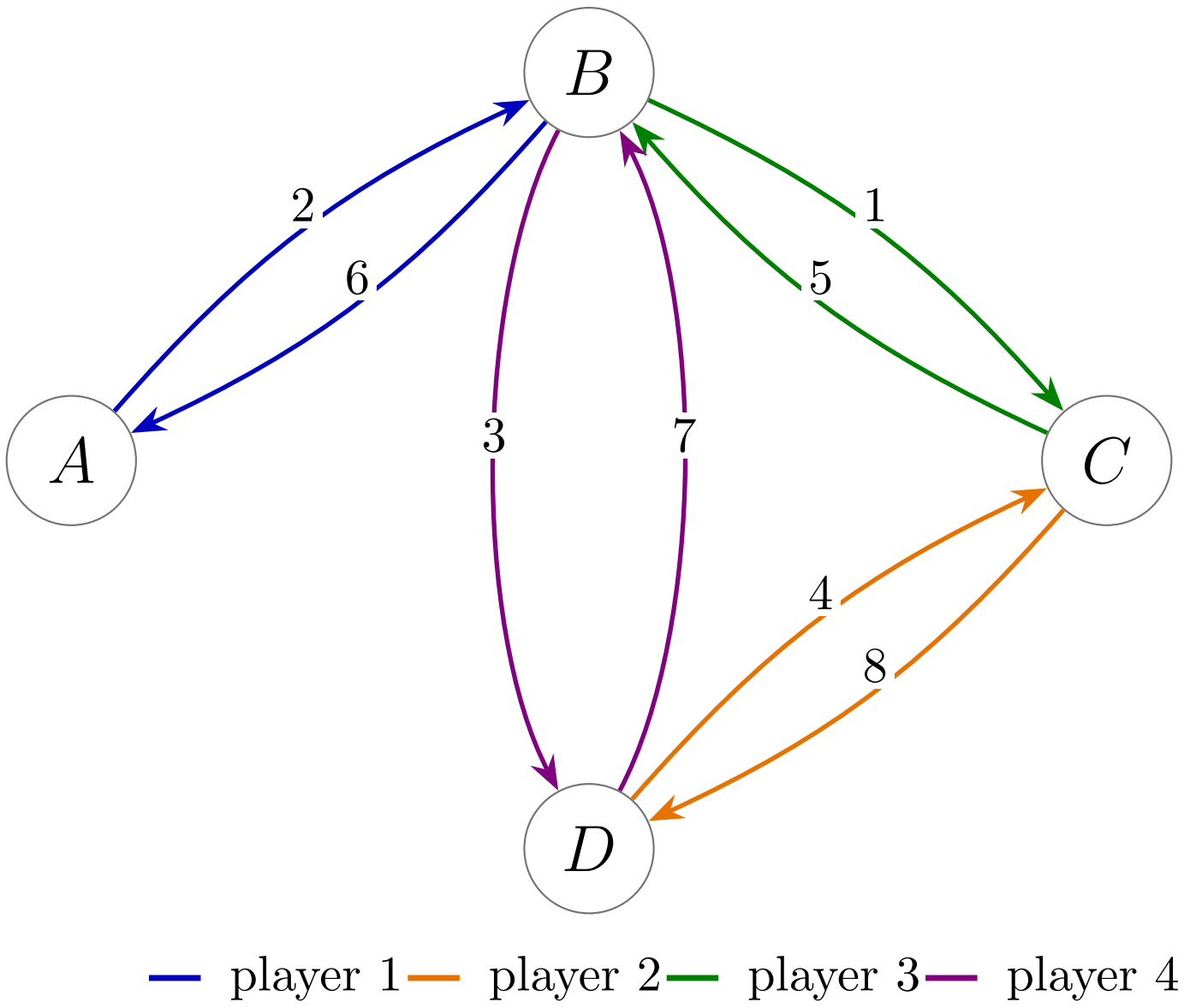

The proof follows a similar elimination argument, and the details are deferred to Appendix \ref{app: costs 4}. As in the utility-maximization case, the conflicting incentives can be illustrated by a cycle of profitable
deviations, shown in Figure~\ref{fig: no NE costs}.

The cycles in Figures~\ref{fig: no NE utility} and \ref{fig: no NE costs} have quite different structures: in the
cost-minimization game, each of the four players moves back and forth between
the same two resources, and the cycle consists of eight deviations; in the
utility-maximization game, five of the six players take part, the cycle
consists of twelve deviations, and one player moves through three different
resources. This illustrates the variety of cycles that can arise even in
small games.

A direct check of all $4^4=256$ profiles shows that the game
$\Gamma^C$ in the proof of Proposition~5 has no $(1+\varepsilon)$-PNE for
$\varepsilon<0.0798$. We will use this fact in a further example in
Section~\ref{sec: disc 5}.

\subsection{Discussion}\label{sec: disc 4}
\paragraph{The role of weight-scaling.}  Without the weight-scaling, every singleton game with resource-dependent weights has an exact PNE (and FIP) by the lexicographic argument \citep{even2003convergence}. Thus, the weight-scaling is essential for Propositions~\ref{prop:four-resources-no-pne} and \ref{prop: no NE costs 4}.

\paragraph{Congestion games on matroids.} As we noted in the introduction, \cite{ackermann2009pure} showed that in weighted congestion games with player-independent cost functions, a PNE exists if the strategies available
to a player are bases of a matroid. Since singleton strategies are indeed such bases, our Proposition~\ref{prop: no NE costs 4} shows that the result of \cite{ackermann2009pure} cannot be extended to cost-minimization RDWS games (proportional congestion games with resource-dependent demands). This conclusion cannot be made from the disequilibrium construction in \cite{harks2016congestion} since it uses strategy spaces not satisfying the matroid property.

\paragraph{Example from \cite{xu2025ppa}.} Independently of our work, \cite{xu2025ppa} provide an example with no PNE in a version of the resource allocation game where the players are allowed to have zero weights and a player always gets a utility of 0 at a resource where her weight is zero (even when being alone there). In this way, some resources are \emph{a priori} ruled out for some players.\footnote{This corresponds to a game without universal availability. In the terminology of \cite{BILO202397}, such games are not \emph{symmetric}.} This version cannot be approximated arbitrarily closely by our game with strictly positive weights, since for any $\varepsilon>0$, the utility of a player with $w_{ir}=\varepsilon$ when she is alone at $r$ is still $\mu_r>0$, not zero. Consequently, nonexistence of a PNE in the zero-weight version does not automatically carry over to games with strictly positive weights for which the conjecture in \cite{gusev2024existence} was stated, although one may check that replacing zero weights with a small $\varepsilon=10^{-4}$ in the example from \cite{xu2025ppa} actually still yields an example without a PNE. Our no-PNE example for the resource allocation game has a smaller number of players (six versus seven) and a different cycle structure than that of \cite{xu2025ppa}. At the same time, our no-PNE example for cost-minimization games in the proof of Proposition~\ref{prop: no NE costs 4} has a cycle structure similar to that in the example of \cite{xu2025ppa}.

\paragraph{Consistent sets of payoff functions for singleton RDWS games.} 
The above results show that even in singleton RDWS games, a PNE does not necessarily exist. This is true for both cost-minimization games and utility-maximization games under own-weight monotonicity of utility. However, \cite{BILO202397}, \cite{gusev2024existence}, and \cite{xu2025ppa} show that the (singleton) resource allocation game always has a PNE if all resources have the same manna, i.e., $\mu_{r_1}=\mu_{r_2}$ for any two resources $r_1$ and $r_2$. It is easy to see that the result remains valid when $f_r(x)=\mu/(k_r+x)$ where $k_r$ are shift parameters. 
Recall from \cite{harks2012existence} and \cite{harks2016congestion} that a set of cost functions $\mathcal{C}$ is \emph{consistent} for a class of games if any game in this class has a PNE as long as the resources have cost functions $c_r\in\mathcal{C}$.
The above thus implies that 
for the class of \emph{singleton} RDWS games, not only the sets of affine functions $f_r$ are consistent; the set $\mathcal{C}_1$ of hyperbolic functions $f_r(x)=\mu/(k_r+x)$, where $\mu$ is the same for all $f_r\in \mathcal{C}_1$, is consistent as well.\footnote{The sameness of the constant $\mu$ resembles the result in \cite{harks2012existence} that all exponential functions in a set of cost functions consistent for congestion games with resource-independent weights must share the same rate parameter $\phi$.} The corresponding result for cost-minimization games is that the set $\mathcal{C}_2$ of cost functions of the form $c_r(x)=a/(b_r-x)$ is consistent in singleton RDWS games.\footnote{Here, one has to assume that the maximum possible load at resource $r$ is less than $b_r$.} This raises the general question of finding all consistent sets of payoff functions for singleton RDWS games. To the best of our knowledge, this question is open; in this paper, we do not attempt to tackle it.

\section{Approximate PNE with many players}\label{sec: asympt}

In this section, we show that despite the negative results in Section~\ref{sec: counterexample} (and the negative results in \cite{harks2016congestion}), an approximate PNE with \emph{vanishing} relative error exists when the number of players $n$ is large, even in non-singleton games. In other words, we establish the existence of a $(1+o(1))$-approximate PNE as $n\to\infty$. We prove this result under the assumption that the functions $f_r(x)$ (resp., $c_r(x)$) converge to 0 (resp., diverge to $\infty$) as $x\to\infty$, but not too fast---slower than the exponential function. As we will see, there are again differences between the utility-maximization and cost-minimization cases. Unlike the analysis of exact equilibria in Section~\ref{sec: 2 resources}, here the difference will lie not in the properties of $f_r$ and $c_r$ functions that one needs to impose to get a result, but in the required properties of the asymptotic behavior of players' sets of strategies. 

Our proof technique is based on an approximate potential function which is just a simple integral analog of the classic Rosenthal's potential used for unweighted potential games. 
Namely, we consider the potential

\begin{equation}\label{our potential}
\Phi_f(\bm s):=\sum_{r\in R}\int_A^{\sum\limits_{i: r\in s_i}w_{ir}}f_r(x)dx = \sum_{r\in R}\int_A^{\ell_r(\bm s)}f_r(x)dx.
\end{equation}

Integral-like constructions of an approximate potential for weighted congestion games with resource-independent weights are used by \cite{hansknecht2014approximate}, \cite{christodoulou2019price}, and \cite{caragiannis2021approximate}. \cite{giannakopoulos2023unifying} provide a unifying treatment, showing that for a general cost function $c_r(x)$, one can construct an approximate potential as in \eqref{our potential}, with $c_r(x)$ in place of $f_r(x)$ and an additional term of the form $\sum_r \xi_r\sum_{i: r\in s_i} w_ic_r(w_i)$. Adding the second term is often important for getting good approximation properties. It is then perhaps surprising that for our purpose---establishing the existence of a $(1+o(1))$-approximate PNE---the simple integral potential \eqref{our potential} suffices, and the argument goes through for the games with resource-dependent weights. 

Recently, \cite{gusev2024existence} showed that the resource allocation game (i.e., the singleton game with $f_r(x)=\mu_r/x$) has an approximate equilibrium with vanishing error. For this, \cite{gusev2024existence} used an approximate potential
\begin{equation}
\label{gusev potential}
P(\bm s)=\prod_{r\in R}\left(\sum\limits_{i: s_i=r}w_{ir}\right)^{\mu_r} = \prod_{r\in R}\left(\ell_r(\bm s)\right)^{\mu_r}
\end{equation}
and showed that its maximizer $\bm s^*$ is the desired approximate equilibrium. However, after taking the logarithm of $P(\bm s)$, one sees that the seemingly ad-hoc potential \eqref{gusev potential} is essentially a special case of \eqref{our potential}, because $\mu_r\ln (\ell_r)=\int_A^{\ell_r}\frac{\mu_r}{x}dx+\mbox{const}$.
Our Theorem~\ref{utility non-singleton} below may be regarded as a generalization of the special result for the resource allocation game in \cite{gusev2024existence}. The analysis using the general potential \eqref{our potential} allows us to establish general, nonparametric conditions on $f_r(x)$ and $c_r(x)$ under which an approximate equilibrium with vanishing relative error exists. 

Our definition of an approximate PNE is standard: we 
consider equilibria with relative, rather than absolute error $\varepsilon$. Since for utility-maximization games this concept of an approximate PNE is less familiar than for cost-minimization games, we state the two definitions separately.

\begin{definition}
A profile of strategies $\bm s^*$ is \emph{a $(1+\varepsilon)$-approximate PNE ($(1+\varepsilon)$-PNE)} of a utility-maximization game $\Gamma^U$ if for any $i$ and deviation $s'_i$ we have
\begin{equation}\label{desired_result}
 (1+\varepsilon)U_i(s^*_i,\bm s^*_{-i})\geq U_i(s'_i,\bm s^*_{-i}).  
\end{equation}
\end{definition}
That is, by deviating from such an approximate Nash equilibrium, any player can increase her utility by at most a factor of $(1+\varepsilon).$     

\begin{definition}
A profile of strategies $\bm s^*$ is \emph{a $(1+\varepsilon)$-approximate PNE ($(1+\varepsilon)$-PNE)} of a cost-minimization game $\Gamma^C$ if, for any $i$ and deviation $s'_i$, we have
\begin{equation}\label{def: cost approx NE}
C_i(s^*_i,\bm s^*_{-i})\leq  (1+\varepsilon)C_i(s'_i,\bm s^*_{-i}).  
\end{equation}
\end{definition}
That is, by deviating from such an approximate Nash equilibrium any player can decrease her costs by at most a factor of $(1+\varepsilon).$  Note that the factor $(1+\varepsilon)$ appears on the different sides of the inequality in the utility and costs cases.
In this section, we will show that for sufficiently large $n$, there exists a $(1+\varepsilon)$-PNE with the error $\varepsilon$ being arbitrarily small; that is, there exists a $(1+o(1))$-PNE as $n\to\infty$.

In non-singleton games, there may be rich heterogeneity of players with respect to their opportunities, i.e., strategy sets $S_i\subset 2^R$. Let us call a particular $S_i$ an \emph{opportunity type}. We denote an opportunity type by $t$; as $t$ is a set of subsets of $R$, $t\in 2^{2^R}$. Note that players of the same opportunity type may have different weights.

When increasing the number of players $n$ to infinity, one has to think about how the players' opportunity types evolve. Let $(\Gamma_n)_{n=1}^{\infty}$ be a sequence of games,\footnote{We impose no relation between consecutive games in the sequence beyond the
fixed set of resources $R$ and the fixed functions $(f_r)_{r\in R}$
(respectively, $(c_r)_{r\in R}$). In particular, $\Gamma_{n+1}$ need not be
obtained from $\Gamma_n$ by adding a player: the weights and strategy sets of
the players may change from one game to the next. The natural scheme in which
new players are appended to an existing game is, of course, a special case. 
} and let $Q(\Gamma_n)\subset  2^{2^R}$ be the set of opportunity types of players in the game $\Gamma_n$. Let $Q\left((\Gamma_n)_{n=1}^{\infty}\right):= \cup_{n\geq1} Q(\Gamma_n)$ be the set of all opportunity types encountered along the sequence. 
For $t\in Q\left((\Gamma_n)_{n=1}^{\infty}\right)$, let $N_t(n)\geq 0$ be the number of players of opportunity type $t$ in the game $\Gamma_n$. A type $t$ occurs in $Q(\Gamma_n)$ for infinitely many $n$ (is asymptotically present) if $\limsup\limits_{n\to\infty} N_t(n)>0$. 

As we will see below, one assumption that ensures that a $(1+o(1))$-approximate PNE exists is simply that the number of players of every asymptotically present opportunity type tends to infinity: for every $t$ such that  $\limsup\limits_{n\to\infty} N_t(n)>0$, we actually have $\lim\limits_{n\to\infty} N_t(n)=\infty$. This will indeed be our assumption in the case of cost-minimization games. Curiously, for utility-maximization games it will be sufficient to assume less. Namely, it will be sufficient to assume only that the set of opportunity types $t$ with $\lim\limits_{n\to\infty} N_t(n)=\infty$ covers the whole set of resources $R$, in the sense that for every $r\in R$ there is an opportunity type $t$ such that $\lim\limits_{n\to\infty} N_t(n)=\infty$ and $r$ is available to $t$ as part of some strategy. In this case, we allow that for some asymptotically present types $t$, $N_t(n)$ remains bounded. This subtle difference between cost-minimization and utility-maximization cases stems from the fact that, unlike in the utility-maximization games, in the cost-minimization games one cannot, in general, ensure that every single resource will be heavily loaded at an extremum of potential $\bm s^*_n$; instead, one has to resort to type-by-type analysis.

We say that a strictly positive function $g(x)$ is \emph{regular}
if the limit $\lim_{x\to\infty}g(x-B)/g(x)$ exists in extended real numbers for every $B>0$. A vast majority of monotone (increasing or decreasing) functions that arise in applications are regular.

\subsection{Utility-maximization games}\label{sec: utility asympt}

In Theorem~\ref{utility non-singleton}, we show that a $(1+o(1))$-PNE exists in utility-maximization games under the assumptions discussed above. Note that, unlike Theorem~\ref{thm: PNE utility 2 resources} from Section~\ref{sec: 2 resources}, Theorem~\ref{utility non-singleton} does not require the games to satisfy own-weight monotonicity of utility.

\begin{theorem}\label{utility non-singleton}
Consider a sequence of utility-maximization RDWS games $(\Gamma_n^U)_{n=1}^{\infty}$ with $\Gamma_n^U\in \mathcal{G}^U$ such that $\Gamma_n^U$ has $n$ players\footnote{This can be relaxed by letting the game $\Gamma_k$ ($k=1,2,\ldots$) have $n(k)$ players with $n(k)\to\infty$ as $k\to\infty$.} and all games in the sequence have the same fixed set of resources $R$ and functions $(f_r)_{r\in R}$.
Suppose that:
\begin{enumerate}
    \item The functions $f_r$ are regular and also converge to 0 as $x\to+\infty$, but not too fast: for every $r\in R$,
\begin{equation}\label{subexp}
\lim\limits_{x \to + \infty} f_r(x) = 0\mbox{ but } \lim\limits_{x \to + \infty} \exp(\alpha x)f_r(x) = +\infty \mbox{ for all }\alpha>0.
\end{equation}
\item There exist constants $A$, $B$ with $0<A<B<\infty$ such that for every $n\geq 1$, every $i=1,\ldots,n$ and $r\in R$, $(w_{ir})_n\in[A,B]$.
\item For every resource $r\in R$, there exists an opportunity type $t$ with count tending to infinity that can reach $r$ via some strategy. That is, 
\begin{equation}\label{cond 3 utility}
\forall r\in R, \exists t\in Q\left((\Gamma_n)_{n=1}^{\infty}\right) \mbox{ such that }\lim\limits_{n\to\infty} N_t(n)=\infty\mbox{ and }r\in s\mbox{ for some }s\in t.     
\end{equation}
\end{enumerate}
Then, for any $\varepsilon>0$, there exists $n_0$ such that for all $n>n_0$, $\Gamma^U_n$ has a $(1+\varepsilon)$-PNE. 
\end{theorem}

\begin{proof}
For every $n$, let $\bm s^*_n$ be a maximizer (over $S=\times_{i=1}^n S_i$) of the potential
\footnote{If for some profile $\bm s_0$, a resource $r$ is empty, $\ell_r(\bm s_0)=0$ and the integral $\int_A^0 f_r(x)dx$ may equal $-\infty$ for some $f_r(x)$ (e.g, $f_r(x)=\mu_r/x$). Suppose this is so and $\Phi_f(\bm s_0)=-\infty$. However, by condition \eqref{cond 3 utility}, for all sufficiently large $n$, there exists a feasible profile $\tilde{\bm{s}}$ at which every resource is occupied. We have $\Phi_f(\tilde{\bm s})>-\infty$ , and hence $\bm s_0$ cannot be its maximizer. Thus, for sufficiently large $n$, for any maximizer $\bm s^*_n$, we have $\Phi_f(\bm s^*_n)>-\infty$; we further consider only such $n$.} 
\begin{equation*}
\Phi_f(\bm s)=\sum_{r\in R}\int_A^{\ell_r(\bm s)}f_r(x)dx.  
\end{equation*}

\textbf{Step 1.} We show that under the stated assumptions, $\ell_r(\bm s^*_n)\to\infty$ as $n\to \infty$ for every resource $r\in R$.

Towards a contradiction, suppose that for some resource $r'$, the number of players with $r'\in (s_i^*)_n'$ remains bounded along some subsequence as $n\to\infty$. The total weight at this resource along the subsequence remains bounded by some $M>0$, i.e., $\ell_{r'}<M$.

By assumption, the resource $r'$ is reachable by some type $t'$ with $N_{t'}(n)\to\infty$ via some strategy $s'$. As the number of strategies available to $t'$ is finite, there is some strategy $\tilde{s}$ which is played by an unbounded number of players of type $t'$ at $\bm s^*_n$. Extract a subsequence along which the number of players being assigned strategy $\tilde{s}$ tends to infinity.
So now we work with a subsequence along which at $\bm s^*_n$, the load at $r'$ is bounded while the load at every resource $r\in \tilde{s}$ tends to infinity.

Now reassign an arbitrary player $i$ (of type $t'$) from $\tilde{s}$ to $s'$. This causes a gain in $\Phi_f$ at resources $r\in s'\setminus \tilde{s}$ (including $r'$) and a loss in $\Phi_f$ at resources $r\in \tilde{s}\setminus s'$.
\begin{itemize}
    \item The gain in $\Phi_f$ at resources $r\in s'\setminus \tilde{s}$ will be
    \[\hspace*{-0.8 \leftmargin} \sum_{r\in s'\setminus \tilde{s}}\int_{\ell_{r}(\bm s^*_n)}^{\ell_{r}(\bm s^*_n)+w_{ir}}f_{r}(x)dx \ge \int_{\ell_{r'}(\bm s^*_n)}^{\ell_{r'}(\bm s^*_n)+w_{ir'}}f_{r'}(x)dx > w_{ir'}f_{r'}(\ell_{r'}(\bm s^*_n)+w_{ir'}) > Af_{r'}(M+B) > 0,\]
    where the first inequality is by the positivity of $f_r(x)$, the second by the fact that $f_{r'}(x)$ is strictly decreasing, the third by this fact, the boundedness of individual weights, and by our supposition that $\ell_{r'}(\bm s^*_n)<M$, and the fourth by the positivity of $f_{r'}(x)$. 
    \item The loss in $\Phi_f$ at resources $r\in \tilde{s}\setminus s'$ will be    
    \[\sum_{r\in \tilde{s}\setminus s'}\int_{\ell_{r}(\bm s^*_n)-w_{ir}}^{\ell_{r}(\bm s^*_n)}f_{r}(x)dx \le \sum_{r\in \tilde{s}\setminus s'}w_{ir}f_{r}(\ell_{r}(\bm s^*_n)-w_{ir})\le\sum_{r\in \tilde{s}\setminus s'}Bf_r(\ell_{r}(\bm s^*_n)-B)\to 0\]
as $n\to\infty$; the inequalities are due to the fact that $f_r(x)$ are strictly decreasing and the bounds on individual weights, and the convergence to 0 is by our choice of $\tilde{s}$, the fact that $\lim\limits_{x\to \infty} f_r(x)=0$, and the fact that the set of resources over which we take the sum stays fixed.
\end{itemize}
Thus, the gain in $\Phi_f$ from such a reassignment is bounded away from 0 while the loss converges to 0 as $n\to\infty$. Hence, for sufficiently large $n$, this reassignment increases the potential $\Phi_f$, which contradicts $\bm s^*_n$ being its maximizer for such $n$.

This shows that $\ell_r(\bm s^*_n)\to\infty$ as $n\to \infty$ for every resource $r\in R$.

\textbf{Step 2.} 
Now we show that the strategy profile $\bm s^*_n$ is indeed the desired approximate PNE for all sufficiently high $n$.

\begin{lemma}\label{limit lemma}
If $f_r(x)$ is decreasing, regular and satisfying \eqref{subexp}, then \begin{equation}\label{f_cond}
\lim_{x\to\infty} \frac{f_r(x-B)}{f_r(x)}=1.
\end{equation}
\end{lemma}

\begin{proof}
By regularity, the limit in question $L\in [0,+\infty]$ exists. As $f_r$ is decreasing, $L\geq 1$. Towards a contradiction, suppose that $L>1$. Take $\lambda\in(1,L)$. Then, for large $x$, $f_r(x-B)>\lambda f_r(x)$, so $f_r(x+B)<f_r(x)/\lambda$, and iterating, $f_r(x+kB)< f_r(x)/\lambda^k$. Fixing $x=x_0$, we then get $\lambda^k f_r(x_0+kB)<f_r(x_0)$ which contradicts the sub-exponentiality of $f_r$ that implies that $\lambda^k f_r(x_0+kB)$ is unbounded as $k\to\infty$.
\end{proof}

Consider the strategy profile $\bm s^*_n$ and another strategy profile $\bm s'$ which differs from $\bm s^*_n$ only in the position of player $i$ so that she moved from $(s^*_n)_i$ to some other strategy $s'_i$. Let $U_i^{\mathrm{add}}$ be the utility of $i$ from the added resources $r\in s'_i\setminus (s^*_n)_i$ and $U_i^{\mathrm{rem}}$ be the utility of $i$ from removed resources $r\in (s^*_n)_i\setminus s'_i$. If none of the resources are removed, the potential would strictly increase upon reassigning the player $i$ from $(s^*_n)_i$ to $s'_i$, a contradiction. Thus, some resources are removed, i.e., $(s^*_n)_i\setminus s'_i$ is nonempty.
First, we show that for all sufficiently large $n$, $U_i^{\mathrm{add}}\leq (1+\varepsilon)U_i^{\mathrm{rem}}$. For brevity, we write $\ell_r$ for $\ell_r(\bm s^*_n)$ and $s_i^*$ for $(s^*_n)_i$. We have:  
\newcommand{\why}[1]{\tag*{\small(#1)}}

\begin{align*}
U_i^{\mathrm{add}}
  &= \sum_{r\in s_i'\setminus s_i^*} w_{ir} f_r(\ell_r + w_{ir}) \\
  &\le \sum_{r\in s_i'\setminus s_i^*} \int_{\ell_r}^{\ell_r+w_{ir}} f_r(x)\,dx
     \why{as $f_r$ is decreasing} \\
  &\le \sum_{r\in s_i^*\setminus s_i'} \int_{\ell_r-w_{ir}}^{\ell_r} f_r(x)\,dx
     \why{as $\bm s_n^*$ maximizes $\Phi_f$} \\
  &\le \sum_{r\in s_i^*\setminus s_i'} w_{ir} f_r(\ell_r-w_{ir})
     \why{as $f_r$ is decreasing} \\
  &= U_i^{\mathrm{rem}}\,
     \frac{\sum_{r\in s_i^*\setminus s_i'} w_{ir} f_r(\ell_r-w_{ir})}
          {\sum_{r\in s_i^*\setminus s_i'} w_{ir} f_r(\ell_r)}
     \why{definition of $U_i^{\mathrm{rem}}$, nonemptiness of $s_i^*\setminus s'_i$.} \\
  &\le U_i^{\mathrm{rem}}\,
     \frac{\sum_{r\in s_i^*\setminus s_i'} w_{ir} f_r(\ell_r-B)}
          {\sum_{r\in s_i^*\setminus s_i'} w_{ir} f_r(\ell_r)}
     \why{as $f_r$ is decreasing and positive, $w_{ir}\le B$} \\
  &= U_i^{\mathrm{rem}}\,
     \frac{\sum_{r\in s_i^*\setminus s_i'} w_{ir} f_r(\ell_r)\,
           \frac{f_r(\ell_r-B)}{f_r(\ell_r)}}
          {\sum_{r\in s_i^*\setminus s_i'} w_{ir} f_r(\ell_r)} \\
  &\le U_i^{\mathrm{rem}} \max_{r\in s_i^*\setminus s_i'}
     \frac{f_r(\ell_r-B)}{f_r(\ell_r)}
     \why{as weighted average $\le$ maximum} \\
  &\le U_i^{\mathrm{rem}} \max_{r\in R}
     \frac{f_r(\ell_r-B)}{f_r(\ell_r)}
     \why{as $s_i^*\setminus s_i'\subseteq R$} \\
  &\le (1+\varepsilon)\,U_i^{\mathrm{rem}}.
     \why{for large $n$, by Step~1, Lemma~2, and finiteness of $R$}
\end{align*}

Now, let $U^{\mathrm{keep}}_i\geq 0$ be the utility of $i$ from kept resources $r\in s^*_i\cap s'_i$. 
We have 
\[(1+\varepsilon)U_i(\bm s^*)=(1+\varepsilon)U_i^{\mathrm{rem}}+(1+\varepsilon)U_i^{\mathrm{keep}}\geq U_i^{\mathrm{add}}+U^{\mathrm{keep}}_i=U_i(s'_i, \bm s^*_{-i}),\]
where the inequality follows from $(1+\varepsilon)U_i^{\mathrm{rem}}\geq U_i^{\mathrm{add}}$, proved above, and $U^{\mathrm{keep}}_i\geq 0$.
Thus, for all sufficiently large $n$, $\bm s^*_n$ is a $(1+\varepsilon)$-PNE.
\end{proof}

Theorem~\ref{utility non-singleton} admits the following corollary which is useful when one is unwilling to make assumptions about which types $t$ tend to infinity and which do not.

\begin{corollary}\label{every resource}
The conclusion of Theorem~\ref{utility non-singleton} holds if its condition 3 is replaced with the following: for every $n$, every resource is reachable by every player via some strategy in the game $\Gamma^U_n$.
\end{corollary}

\begin{proof}
Suppose the conclusion fails. Then there exist \(\varepsilon>0\) and a subsequence of games with population sizes \(n_k\to\infty\), none having a \((1+\varepsilon)\)-PNE. There are finitely many possible opportunity types, say \(K\). In each game, some type has at least \(n_k/K\) players. Passing to a further subsequence, we may choose the same type \(t\) throughout. Its population therefore tends to infinity along this subsequence.
Every resource is reachable by every player, so type \(t\) can reach every resource. Thus, the condition \eqref{cond 3 utility} holds along this subsequence, and the remaining assumptions are inherited from the original sequence. Theorem~\ref{utility non-singleton} applies to this subsequence (taken as the new input sequence) and implies that sufficiently large games in this subsequence have a \((1+\varepsilon)\)-PNE, a contradiction.
\end{proof}

For an illustration, consider the following non-singleton resource allocation game.
Suppose there are entrepreneurs of two opportunity types. ``Weak'' entrepreneurs can only work in one niche (market) at a time and can choose any niche. ``Strong" entrepreneurs can work in two niches simultaneously and can choose any pair of niches. Different entrepreneurs of the same opportunity type may have different weights reflecting their relative abilities to succeed in various niches. 
An entrepreneur's utility (profit) in a niche is as in the resource allocation game, so a weak entrepreneur's utility is given by \eqref{eq:rag} and a strong one's is given by 
\[U_{i}(\{r_1,r_2\},\bm s_{-i})=\frac{w_{ir_1}}{\sum\limits_{j: r_1\in s_j}w_{jr_1}}\mu_{r_1}+\frac{w_{ir_2}}{\sum\limits_{j: r_2\in s_j}w_{jr_2}}\mu_{r_2},\]
where $s_i=\{r_1,r_2\}$ is the pair of niches that a strong entrepreneur chooses. Clearly, condition~1 of Theorem~\ref{utility non-singleton} holds for $f_r(x)=\mu_r/x$. Suppose the weights are uniformly bounded as in condition 2 of Theorem~\ref{utility non-singleton}. Since every resource is reachable by every player, a $(1+\varepsilon)$-approximate PNE exists in this game for sufficiently large $n$ by Corollary~\ref{every resource} even if the number of entrepreneurs of some type remains bounded as $n\to\infty$.

\subsection{Cost-minimization games}
In this section, we provide a version of Theorem~\ref{utility non-singleton} for cost-minimization games. In Theorem~\ref{costs non-singleton} below, Condition 1 of Theorem~\ref{utility non-singleton} is replaced with a straightforward analog for costs (the sub-exponential decrease to 0 is changed to sub-exponential increase to $\infty$); condition 2 is identical; however, condition 3 is significantly modified. In fact, we show in Section~\ref{sec: disc 5} that in the costs case, it is not sufficient to assume condition 3 from Theorem~\ref{utility non-singleton}; unlike the utility case, no $(1+o(1))$-approximate PNE may exist if we only assume that the set of resources is ``covered" by the opportunity types tending to infinity.
Instead, we impose the condition that the count of every asymptotically present type tends to infinity.

\begin{theorem}\label{costs non-singleton}
Consider a sequence of cost-minimization RDWS games $(\Gamma_n^C)_{n=1}^{\infty}$ with $\Gamma_n^C\in \mathcal{G}^C$ such that $\Gamma_n^C$ has $n$ players and all games in the sequence have the same fixed set of resources $R$ and functions $(c_r)_{r\in R}$. Suppose that:
\begin{enumerate}
\item The functions $c_r(x)$ are regular and approach infinity, but not too fast: for every $r\in R$,
\begin{equation}\label{subexp_costs}
\lim\limits_{x \to + \infty} c_r(x) = +\infty\mbox{ but } \lim\limits_{x \to + \infty} \exp(-\alpha x)c_r(x) = 0 \mbox{ for all }\alpha>0.
\end{equation}
\item There exist constants $A$, $B$ with $0<A<B<\infty$ such that for every $n\geq 1$, every $i=1,\ldots,n$ and $r\in R$, $(w_{ir})_n\in[A,B]$.
\item The number of players of every asymptotically present opportunity type tends to infinity. That is, 
\begin{equation}\label{cond 3 costs}
\forall t\in Q\left((\Gamma_n)_{n=1}^{\infty}\right),\mbox{ } \limsup\limits_{n\to\infty} N_t(n)>0\Rightarrow \lim\limits_{n\to\infty} N_t(n)=\infty.    
\end{equation}
\end{enumerate}
Then, for any $\varepsilon>0$, there exists $n_0$ such that for all $n>n_0$,  $\Gamma^C_n$ has a $(1+\varepsilon)$-PNE. 
\end{theorem}

\begin{proof}
For every $n$, let $\bm s^*_n$ be a minimizer (over $S=\times_{i=1}^n S_i$) of the potential
\begin{equation*}
\Phi_c(\bm s)=\sum_{r\in R}\int_A^{\sum\limits_{i: r\in s_i}w_{ir}}c_r(x)dx.  
\end{equation*} 

\textbf{Step 1.} Unlike the utility-maximization case, in the cost-minimization case, it is no longer true that the load at \emph{every resource} goes to infinity at $\bm s^*_n$. Instead, we show that at $\bm s^*_n$, every combination of resources available to a type with infinity-tending count must have diverging total costs, i.e., for any $t$ with $\lim_{n\to\infty} N_t(n)=+\infty$, and every $s\in t$,
\[\sum_{r\in s} Ac_r(\ell_r(\bm s^*_n))\to\infty\mbox{ as }n\to\infty.\footnote{Some of the loads $\ell_r(\bm s^*)$ may be equal to zero. In such cases, $c_r(0)$ should be understood as $\lim_{x\to0+}c_r(x)$ which is well-defined by the monotonicity and positivity of $c_r(x)$. Since no player ever faces a load of zero (the load includes her weight), this
convention does not affect payoffs.}\] 

Towards a contradiction, suppose that for some type $t$  with $\lim_{n\to\infty} N_t(n)=+\infty$ there is $s'\in t$ such that  $\sum_{r\in s'} Ac_r(\ell_r(\bm s^*_n))$ stays bounded along some subsequence. Given that $\lim_{x\to\infty} c_r(x)=\infty$, this implies that there exists $M>0$ such that for all $r\in s'$, $\ell_r(\bm s^*_n)<M$ along this subsequence.

As the number of strategies available to $t$ is finite, there is some strategy $\tilde{s}$ which is played by an unbounded number of players of type $t$ along $\bm s^*_n$. Extract a subsequence along which the number of players being assigned strategy $\tilde{s}$ tends to infinity.
So now we work with a subsequence along which at $\bm s^*_n$, the load at every $r\in s'$ is bounded while the load at every $r\in \tilde{s}$ tends to infinity. Clearly, $s'\cap \tilde{s}=\emptyset$.

Now reassign an arbitrary player $i$ (of type $t$) from $\tilde{s}$ to $s'$. This causes a gain in $\Phi_c$ at resources $r\in s'\setminus \tilde{s}=s'$ and a loss in $\Phi_c$ at resources $r\in \tilde{s}\setminus s'=\tilde{s}$. 
\begin{itemize}
    \item The gain in $\Phi_c$ at resources $r\in s'$ will be \[\sum_{r\in s'}\int_{\ell_{r}(\bm s^*_n)}^{\ell_{r}(\bm s^*_n)+w_{ir}}c_{r}(x)dx< \sum_{r\in s'}w_{ir}c_{r}(\ell_{r}(\bm s^*_n)+w_{ir})\le \sum_{r\in s'}Bc_{r}(M+B)<\infty,\]
as $\ell_r<M$ for all $r\in s'$. (Other inequalities follow from the monotonicity of $c_r(x)$ and the bounds on weights.)
    \item The loss in $\Phi_c$ at resources $r\in \tilde{s}$ will be 
\[\sum_{r\in \tilde{s}}\int_{\ell_{r}(\bm s^*_n)-w_{ir}}^{\ell_{r}(\bm s^*_n)}c_{r}(x)dx>\sum_{r\in \tilde{s}}w_{ir}c_{r}(\ell_{r}(\bm s^*_n)-w_{ir})\ge \sum_{r\in \tilde{s}}Ac_r(\ell_{r}(\bm s^*_n)-B)\to \infty,\]
as $\ell_r\to\infty$ for all $r\in\tilde{s}$. 
\end{itemize}
Thus, the gain in $\Phi_c$ from such a reassignment is bounded from above while the loss diverges to infinity as $n\to\infty$. Hence, for sufficiently large $n$ this reassignment decreases the potential $\Phi_c$, which contradicts $\bm s^*_n$ being its minimizer for such $n$.

This shows that for any $t$ with $\lim_{n\to\infty}N_t(n)=\infty$, and every $s\in t$,
$\sum_{r\in s} Ac_r(\ell_r(\bm s^*_n))\to\infty\mbox{ as }n\to\infty.$ Let $T^{\infty}$ be the set of types $t$ with $\lim_{n\to\infty} N_t(n)=\infty$. As $T^{\infty}$ is finite, and each $t$ is itself a finite set of strategies, we have 
\[D_n:=\min_{t\in T^{\infty}, s\in t} \sum_{r\in s} Ac_r(\ell_r(\bm s^*_n))\to\infty\mbox{ as }n\to\infty.\]
Starting from some $n$, only players of types $t$ with $\limsup_{n\to\infty}N_t(n)>0$ will appear. By \eqref{cond 3 costs}, these types $t\in T^{\infty}$. Thus, starting from some $n$, every player will be of type $t\in T^{\infty}$. As deviating to strategy $s'_i$ weakly increases the loads on $r\in s'_i$, starting from some $n$, for every player $i$ and every deviation $s_i'$ we have
\begin{equation}\label{uniform bound costs}
C_i(s'_i,\bm s_{-i}^{*})\geq \sum_{r\in s'_i}Ac_r(\ell_r(\bm s^*_n))\geq D_n\to\infty.  
\end{equation}

\textbf{Step 2.}
In this step, we show that $\bm s^*_n$ is the desired $(1+\varepsilon)$-PNE for sufficiently large $n$. Relative to the utility case, we now have a complication coming from resources with potentially bounded loads. We resolve this complication by noting that the costs at resources with sufficiently large loads can still be approximated by a change in the integral, while the costs at other resources are sufficiently small and therefore will constitute a small fraction of the deviation costs which tend to infinity by Step 1. Importantly, the definition of  ``sufficiently large'' can be made independent of $n$ and the choice of player $i$.

First, we will need an analog of Lemma~\ref{limit lemma} for cost functions. Given a function $c_r$, consider $\tilde{f}_r=1/c_r$.\footnote{We use this transformation \emph{only} to establish the limit \eqref{lim c ratio} by Lemma~\ref{limit lemma}. The utility-maximization RDWS game with $\tilde{f}_r=1/c_r$ is not strategically equivalent to the original cost-minimization game, see footnote~\ref{foot: transformations}.} As $c_r$ is increasing, regular and satisfying \eqref{subexp_costs}, $\tilde{f}_r$ is decreasing, regular and satisfying \eqref{subexp}. Thus, by Lemma~\ref{limit lemma} applied to $\tilde{f}_r$,
\begin{equation}\label{lim c ratio}
\lim\limits_{x\to\infty}\frac{c_r(x-B)}{c_r(x)}=\lim\limits_{x\to\infty}\frac{\tilde{f}_r(x)}{\tilde{f}_r(x-B)}=\lim\limits_{x\to\infty}\frac{\tilde{f}_r(x-B)}{\tilde{f}_r(x)}=1.    
\end{equation}

Fix $\varepsilon>0$. By \eqref{lim c ratio}, there exists $M(\varepsilon)>0$ such that for all $x> M(\varepsilon)$ and $r\in R$, $c_r(x)<(1+\varepsilon/2)c_r(x-B)$. $M(\varepsilon)$ does not depend on the number of players $n$.

Consider the strategy profile $\bm s^*_n$. We will show that $\bm s^*_n$ is the desired $(1+\varepsilon)$-PNE for sufficiently large $n$. Consider another strategy profile $\bm s'$ which differs from $\bm s^*_n$ only in the position of player $i$ so that she moved from $(s^*_n)_i$ to some other strategy $s'_i$. 
Let $C_i^{\mathrm{rem}}$ be the costs of $i$ from the removed resources $r\in (s^*_n)_i\setminus s'_i$, $C_i^{\mathrm{add}}$ be the costs of $i$ from the added resources $r\in s'_i\setminus (s^*_n)_i$, and $C_i^{\mathrm{keep}}$ be the cost of $i$ from the unchanged resources $r\in s'_i\cap (s^*_n)_i$. For brevity, we write $s_i^*$ for $(s^*_n)_i$.

For a removed resource with $\ell_r(\bm s^*_n)>M(\varepsilon)$, monotonicity of $c_r$ gives
\begin{multline*}
w_{ir}c_r(\ell_r(\bm s^*_n))<(1+\varepsilon/2)w_{ir}c_r(\ell_r(\bm s^*_n)-B)\\
\le(1+\varepsilon/2)w_{ir}c_r(\ell_r(\bm s^*_n)-w_{ir})
\le(1+\varepsilon/2)\int_{\ell_r(\bm s^*_n)-w_{ir}}^{\ell_r(\bm s^*_n)}c_r(x)\,dx.    
\end{multline*}
For a removed resource with $\ell_r(\bm s^*_n)\le M(\varepsilon)$, we have $w_{ir}c_r(\ell_r(\bm s^*_n))\le Bc_r(M(\varepsilon))$.
Thus, 
\begin{align*}
C_i^{\mathrm{rem}}& =\sum_{\substack{r\in s^*_i\setminus s'_i \\ \ell_r(\bm s^*_n)>M(\varepsilon)}} w_{ir}c_r(\ell_r(\bm s^*_n)) + \sum_{\substack{r\in s^*_i\setminus s'_i \\ \ell_r(\bm s^*_n)\le M(\varepsilon)}} w_{ir}c_r(\ell_r(\bm s^*_n))\\
& \leq (1+\varepsilon/2)\sum_{\substack{r\in s^*_i\setminus s'_i\\ \ell_r(\bm s^*_n)>M(\varepsilon)}}\int_{\ell_r(\bm s^*_n)-w_{ir}}^{\ell_r(\bm s^*_n)}c_r(x)\,dx + \sum_{\substack{r\in s^*_i\setminus s'_i\\ \ell_r(\bm s^*_n)\le M(\varepsilon)}} Bc_r(M(\varepsilon))\\
& \leq (1+\varepsilon/2)\sum_{r\in s^*_i\setminus s'_i}\int_{\ell_r(\bm s^*_n)-w_{ir}}^{\ell_r(\bm s^*_n)}c_r(x)\,dx + \sum_{r\in R} Bc_r(M(\varepsilon)),
\end{align*}
where we used the positivity of costs for the last line.

Further, we have 
\[\sum_{r\in s^*_i\setminus s'_i}\int_{\ell_r(\bm s^*_n)-w_{ir}}^{\ell_r(\bm s^*_n)}c_r(x)\,dx\leq \sum_{r\in s'_i\setminus s^*_i}\int_{\ell_r(\bm s^*_n)}^{\ell_r(\bm s^*_n)+w_{ir}}c_r(x)\,dx\leq \sum_{r\in s'_i\setminus s^*_i}w_{ir}c_r(\ell_r(\bm s^*_n)+w_{ir})=C_i^{\mathrm{add}},\]
where the first inequality is
by the fact that $\bm s^*_n$ is a minimizer of $\Phi_c$ and the second is by the monotonicity of $c_r$. Thus,
\[C_i^{\mathrm{rem}}\leq (1+\varepsilon/2)C_i^{\mathrm{add}}+\sum_{r\in R} Bc_r(M(\varepsilon))\]
and so
\begin{align*}
C_i(\bm s^*_n)=C_i^{\mathrm{rem}}+C_i^{\mathrm{keep}}&\leq (1+\varepsilon/2)(C_i^{\mathrm{add}}+C_i^{\mathrm{keep}})+\sum_{r\in R} Bc_r(M(\varepsilon))\\
&=(1+\varepsilon/2)C_i(\bm s')+\sum_{r\in R} Bc_r(M(\varepsilon))   
\end{align*}
for any $n$, any player $i$ and any deviation $s'_i$ from $s_i^*$. It follows that
\[\frac{C_i(\bm s^*)}{C_i(\bm s')}\leq 1+\varepsilon/2+\frac{\sum_{r\in R} Bc_r(M(\varepsilon))}{C_i(\bm s')}\leq 1+\varepsilon/2+\frac{\sum_{r\in R} Bc_r(M(\varepsilon))}{D_n},\]
where the second inequality holds, starting from some $n$, for every $i$ and every deviation $s_i'$ by \eqref{uniform bound costs}.

As the numerator $\sum_{r\in R} Bc_r(M(\varepsilon))$ does not depend on $n$ and the denominator $D_n$ (not depending on $i$ and $s_i'$) diverges to infinity by Step 1, there exists $n_0$ such that for all $n>n_0$, $\sum_{r\in R} Bc_r(M(\varepsilon))/D_n \leq \varepsilon/2$. Thus, for all $n>n_0$, all $i$ and all deviations $s'_i$ from $s_i^*$, we have
\[\frac{C_i(\bm s^*)}{C_i(\bm s')}\leq 1+\varepsilon/2+\varepsilon/2=1+\varepsilon,\]
as desired.
\end{proof}

Our Theorem~\ref{costs non-singleton} applies directly to the widely studied class of (unscaled) congestion games with resource-independent weights and cost functions being polynomials of degree $d_r>0$  with nonnegative coefficients \citep{hansknecht2014approximate, christodoulou2019price, caragiannis2021approximate}. We record this in the following corollary. 

\begin{corollary}[Standard weighted games with polynomial costs]\label{cwg}
Consider a sequence of games $(\Gamma_n)_{n=1}^{\infty}$ such that $\Gamma_n$ has $n$ players and all games in the sequence have the same fixed set of resources $R$ and functions $(c_r)_{r\in R}$. Suppose that in each game $\Gamma_n$, the weights are resource-independent, the player's payoff is not scaled by her weight, and for each $r\in R$, $c_r(x)$ is a polynomial of degree $d_r>0$ with nonnegative coefficients. Suppose the sequence satisfies conditions 2 and 3 of Theorem~\ref{costs non-singleton}. Then, for any $\varepsilon>0$, there exists $n_0$ such that for all $n>n_0$, $\Gamma_n$ has a  $(1+\varepsilon)$-PNE.
\end{corollary}

\begin{proof}
Multiplying every player's payoff by her weight $w_i>0$, we get a game $\Gamma^C_n\in \mathcal{G}^C$ with the same set of $(1+\varepsilon)$-PNE. All cost functions considered fulfill condition 1 of Theorem~\ref{costs non-singleton}. Thus, all its conditions are fulfilled and so the conclusion of the Theorem follows. 
\end{proof}

\subsection{Discussion}\label{sec: disc 5}
\paragraph{The role of weight-scaling.} The proofs of Theorems~\ref{utility non-singleton} and~\ref{costs non-singleton} rely on
the fact that the change in the potential caused by a player's move,
$\int_{\ell_r}^{\ell_r+w_{ir}} f_r(x)\,dx$, is close to her weight-scaled payoff
$w_{ir} f_r(\ell_r+w_{ir})$. Thus, the weight-scaling is essential for the proofs. The unscaled games with resource-independent weights are also covered because multiplying the payoffs by such a weight does not change the players' incentives. The unscaled games with resource-dependent weights are not covered by our argument.\footnote{Theorem 3 from \cite{harks2016congestion} implies that in terms of exact PNE existence, RDWS games with potentially non-singleton strategies are better behaved than the unscaled games. Namely, for the unscaled games, only the degenerate family of constant cost functions is consistent while for the weight-scaled games, the family of affine cost functions is consistent as well. However,for singleton games this is reversed: as we noted in Section~\ref{sec: disc 4}, singleton unscaled game with resource-dependent weights has an exact PNE by the lexicographic argument while the singleton RDWS games need not have one, as shown by our Propositions~\ref{prop:two-resources-no-pne}, \ref{prop:four-resources-no-pne} and \ref{prop: no NE costs 4}.}

\paragraph{Strength of asymptotic assumptions.}
Note that even though in Theorem~\ref{costs non-singleton}, we require that the number of players of every asymptotically present type $N_t(n)$ tends to infinity, we do not require that every $N_t(n)$ tends to infinity at the same rate. In particular, we allow the relative share of two (asymptotically present) types $N_{t_1}(n)/N_{t_2}(n)$ to tend to 0 or infinity; this is fine as long as every $N_t(n)$ tends to infinity. 

\paragraph{Differences from \cite{christodoulou2023existence}.} Theorem~\ref{costs non-singleton} says that under our assumptions, there exists a $(1+o(1))$-PNE as $n\to\infty$. This result appears to stand in stark contrast with Theorem 5 from \cite{christodoulou2023existence} that states that there exists a sequence of cost-minimization games (with resource-independent weights) that do not have even a $\Theta(n/\ln n)$-PNE. There is no contradiction here. The main difference leading to these opposite conclusions is that we consider the asymptotics with respect to $n$ when the number of resources $|R|$ is fixed while \cite{christodoulou2023existence} allow the number of resources to increase with $n$. Also, in the construction in Theorem 5 of \cite{christodoulou2023existence}, the cost functions $c_r(x)$ do not satisfy $\lim_{x\to\infty} c_r(x)=\infty$ and player weights are not uniformly bounded away from zero, as is required by conditions 1 and 2 of our Theorem~\ref{costs non-singleton}, respectively.

\paragraph{In the costs case, one cannot replace \eqref{cond 3 costs} with \eqref{cond 3 utility}.}
Now, we provide an example showing that in the costs case, one cannot use the asymptotic condition \eqref{cond 3 utility} from Theorem~\ref{utility non-singleton} that covers the utility case. If one imposes only it (but not \eqref{cond 3 costs}), a $(1+o(1))$-PNE may cease to exist. This can happen because in the costs case (unlike the utility case) it is not true that all resources become heavily loaded if \eqref{cond 3 utility} holds. 

Consider a sequence of games $(\Gamma^C_n)_{n=4}^{\infty}$ with the set of resources \[R=\{a_1,a_2,a_3,b_1,b_2,b_3,c_1,c_2,c_3,d_1,d_2,d_3\}.\]
Thus, there are 12 resources that are divided into 4 groups of 3 resources each. The cost functions of the resources $a_1$, $b_1$, $c_1$ and $d_1$ are exactly the same as the cost functions of the resources $A$, $B$, $C$, and $D$ in the proof of Proposition~\ref{prop: no NE costs 4}, respectively. Also, take $c_{a_2}(x)=c_{b_2}(x)=c_{c_2}(x)=c_{d_2}(x)=1.08x$ and $c_{a_3}(x)=c_{b_3}(x)=c_{c_3}(x)=c_{d_3}(x)=x$. 

The players are of 9 opportunity types. There is one bounded opportunity type $t_0=\{\{a_1\},\{b_1\},\{c_1\},\{d_1\}\}$. For every $n\geq 4$, there are exactly 4 players of type $t_0$ and their weights are as in Proposition~\ref{prop: no NE costs 4}. 
Further, define opportunity types $t^a_1=\{\{a_1,a_2\},\{a_3\}\}$ and $t^a_2=\{\{a_2\}\}$; define types $t^b_1$, $t^b_2$, $t^c_1$, $t^c_2$, $t^d_1$, $t^d_2$ analogously to $t^a_1$ and $t^a_2$.
Divide the remaining $n-4$ players approximately equally among the 8 types $t^a_1,\ldots,t^d_2$. We can always divide the players in such a way that $N_t(n)\in\{\lfloor(n-4)/8\rfloor, \lfloor(n-4)/8\rfloor+1\}$ for each of the types $t^a_1,\ldots,t^d_2$.\footnote{This can be achieved by forming the sequence by adding blocks of 8 players of 8 types $t^a_1,\ldots,t^d_2$ repeatedly.

} Thus, for the types $t=t^a_1,\ldots,t^d_2$ we have $\lim\limits_{n\to\infty}N_t(n)=\infty$. The weight of every player of these types is equal to 1 at every resource.

Note that conditions 1 and 2 of Theorem~\ref{costs non-singleton} hold. Condition 3 of Theorem~\ref{utility non-singleton} (but not condition 3 of Theorem~\ref{costs non-singleton}) holds as well since every resource in $R$ can be reached  via some strategy by a type $t$ with $\lim\limits_{n\to\infty}N_t(n)=\infty$.

However, no game in the sequence $(\Gamma^C_n)_{n=4}^{\infty}$ has a $1.07$-PNE, so the conclusion of Theorem~\ref{costs non-singleton} does not hold. Indeed, players of the type $t^a_2$ always choose $\{a_2\}$. Thus, a player of type $t^a_1$ will face costs of at least $1.08(\lfloor(n-4)/8\rfloor+1)$ when choosing $\{a_1,a_2\}$ and costs of at most $(\lfloor(n-4)/8\rfloor+1)$ when choosing $\{a_3\}$. Hence, in any 1.07-PNE any player of type $t^a_1$ will choose $\{a_3\}$. Analogously, any player of type $t^b_1$ will choose $\{b_3\}$, and so on. Thus, in any 1.07-PNE the resources $a_1$, $b_1$, $c_1$ and $d_1$ will not be chosen by the unbounded types. It follows, that the game of the 4 players of the type $t_0$ on  $a_1$, $b_1$, $c_1$ and $d_1$ will be exactly as in the proof of Proposition~\ref{prop: no NE costs 4}, but this game does not have a 1.07-PNE, as we mentioned in Section~\ref{sec: costs 4}. So the full game does not have a 1.07-PNE either.

It then perhaps appears more remarkable that in the utility case, a $(1+o(1))$-PNE under the same type structure will exist by Theorem~\ref{utility non-singleton}. In this case, assigning an unbounded number of players of type $t^a_1$ to the strategy $\{a_1,a_2\}$ becomes compatible with a $(1+o(1))$-PNE. Indeed, even if the resource $a_2$ is the ``bad'' one, it does not ``spoil" the strategy $\{a_1,a_2\}$ as was the case in the cost-minimization game above, because it only adds a positive utility anyway. And once the resources $a_1$ to $d_1$ are heavily loaded by players of types $t^a_1$ to $t^d_1$, assigning players of type $t_0$ to these resources according to a potential maximizer $\bm s^*_n$ ensures that for any one of them, the relative benefit from deviation is arbitrarily small.

Returning to the costs case, imposing the condition \eqref{cond 3 costs} in Theorem~\ref{costs non-singleton} restores the existence of $(1+o(1))$-PNE in this example by making the type $t_0$ unbounded as well. By step 1 of the proof of Theorem~\ref{costs non-singleton}, this forces the cost of any strategy of a player of type $t_0$ to go to infinity; as $t_0$ has only singleton strategies, this forces the resources $a_1$ to $d_1$ to become heavily loaded by players of this type, and thus the relative benefit from deviation can be made arbitrarily small, as in the utility case.

\paragraph{In the utility case, one can replace \eqref{cond 3 utility} with \eqref{cond 3 costs}.} However, the costs' asymptotic assumption \eqref{cond 3 costs} can be used in the utility case. Indeed, for large $n$, only players of opportunity types $t$ with   $\limsup\limits_{n\to\infty} N_t(n)>0$ will stay. By \eqref{cond 3 costs}, the counts of these types tend to infinity. As we assume that for every resource $r$ there exists a player $i$ who can reach $r$ via some strategy, for large $n$ this will be a player of an opportunity type $t$ with $N_t(n)\to\infty$. This type then fulfills \eqref{cond 3 utility}.

\paragraph{The games covered by Theorems~\ref{utility non-singleton}, \ref{costs non-singleton} need not have $(1+o(1))$-FIP.} Even though the games $\Gamma_n$ in Theorems~\ref{utility non-singleton}, \ref{costs non-singleton} have a $(1+o(1))$-PNE, they need not have $(1+o(1))$-FIP. That is, it may well be that for some $\varepsilon_0>0$, and \emph{all} sufficiently large $n$, the game $\Gamma_n$ has a $(1+\varepsilon_0)$-improvement cycle (i.e., an improvement cycle where after each move, the costs of a player decrease by more than a factor of $1+\varepsilon_0$). The reason is that the conclusions of Step 1 of the proofs hold only at the potential extrema $\bm s^*_n$, but not globally. At strategy profiles where some resources are scarcely populated, the $(1+\varepsilon_0)$-improvement cycles may persist for all sufficiently large $n$.\footnote{For an example, take again the singleton game from the proof of Proposition~\ref{prop: no NE costs 4}. Add the fifth resource $E$ with an arbitrary cost function $c_E(x)$ satisfying the conditions of Theorem~\ref{costs non-singleton} and let every player be of the same opportunity type that can choose any one resource. Let four players have weights as in the proof of Proposition~\ref{prop: no NE costs 4} and the other $n-4$ have arbitrary weights satisfying conditions of Theorem~\ref{costs non-singleton}. For every $n\geq 4$, this game has an $1.07$-improvement cycle depicted in Figure~\ref{fig: no NE costs} where the strategy of each of $n-4$ additional players is fixed at $s_i=\{E\}$. Thus, for every $n\geq 4$, the obtained game $\Gamma_n$ does not have the $1.07$-FIP. Nevertheless, by Theorem~\ref{costs non-singleton}, there exists $n_0$ such that for all $n>n_0$ the game $\Gamma_n$ has a 1.07-PNE.} Thus, even though the extrema of $\Phi_f$ and $\Phi_c$ are $(1+o(1))$-PNE, $\Phi_f$ and $\Phi_c$ are not necessarily $(1+o(1))$-approximate potentials as $n\to\infty$. In fact, these functions typically are  $\alpha$-approximate potentials only for larger values of $\alpha$.

\section{Conclusion}\label{sec: conclusion}

We have studied the existence of pure Nash equilibria in congestion games in
which a player's weight may depend on the resource and her payoff at each
resource is scaled by her weight there (the second condition corresponds to proportional sharing of costs or output).
With two resources, a PNE exists in
every cost-minimization RDWS game and in every utility-maximization RDWS game
satisfying own-weight monotonicity, even though improvement dynamics may cycle;
existence is established through an alternating algorithm. With more than two resources, a PNE may fail to exist even in singleton games in which every resource is available to every player, both
in the utility and the cost case. Nevertheless, when the number of
resources is fixed, weights are bounded, and payoff functions are
sub-exponential, a $(1+o(1))$-approximate PNE exists as the number of players
grows, under assumptions on the population that differ between the utility and
the cost case. 

Two directions for further research appear natural (among others). First, our approximation
result says that the relative error vanishes as the number of players $n$ grows, but does not say exactly how fast. Characterizing the precise rate of
convergence for specific classes of games (for instance, games with polynomial
cost functions) would refine the $(1+o(1))$ bound. Such a characterization may
also improve, for each finite $n$, the known bounds on the approximation ratio
that can be guaranteed.
Second, our singleton results raise the question of which sets of payoff
functions are consistent for singleton RDWS games, that is, guarantee a PNE in
every game built from them. As discussed in Section~\ref{sec: disc 4}, affine functions,
hyperbolic utility functions with a common numerator, and the corresponding
family of hyperbolic cost functions are consistent, whereas the examples in
this paper show that consistency fails in general. A complete characterization
of consistent sets of utility and cost functions, in the spirit of
\citet{harks2012existence}, \cite{gairing2013congestion} and \citet{harks2016congestion}, for singleton RDWS games remains an open problem.

\appendix
\section{Omitted proofs}
\subsection{Proof of Proposition~\ref{prop:two-resources-no-pne}}\label{app: two-resources-no-pne}

\begin{proof}
Let $N=\{1,2,3,4,5\}$, $R=\{A,B\}$, and
$S_i=\{\{A\},\{B\}\}$ for every $i\in N$. The weight matrix
$W=(w_{ir})$ is
\[
W=\bordermatrix{
   & A & B\cr
 1 & 4 & 8\cr
 2 & 6 & 5\cr
 3 & 7 & 2\cr
 4 & 6 & 5\cr
 5 & 7 & 2\cr
}.
\]
For $x>0$, define
\[
 f_A(x)=1+\frac{8}{1+2^{4x-66}},
 \qquad
 f_B(x)=1+\frac{8}{1+2^{5x-59}}.
\]
Both functions are strictly positive, infinitely differentiable, and
strictly decreasing, so $\Gamma^U\in\mathcal{G}_s^U$.
Suppose that a PNE exists. The comparisons below follow by
monotonicity and direct substitution.

If player $1$ chooses $B$, players $2$ and $4$ must choose $A$.
Indeed, either of them choosing $B$ would receive at most
\[
 5f_B(13)=\frac{73}{13}<6,
\]
whereas moving to $A$ would yield at least $6f_A(26)>6$.
Players $3$ and $5$ must then choose $B$: either of them
choosing $A$ could move to $B$, since
\[
 7f_A(19)<\frac{22}{3}=2f_B(12).
\]
But player $1$ can now move to $A$, because
\[
 8f_B(12)=\frac{88}{3}<\frac{148}{5}=4f_A(16).
\]
This is a contradiction.

Suppose instead that player $1$ chooses $A$. If both players
$2,4$ choose $B$, then players $3,5$ must choose $A$.
Indeed, either of the latter players choosing $B$ faces a load
of at least $12$, whereas the load at $A$ after moving there
is at most $18$, and
\[
 2f_B(12)=\frac{22}{3}<\frac{511}{65}=7f_A(18).
\]
Player $1$ can then move to $B$, since
\[
 4f_A(18)=\frac{292}{65}<8<8f_B(18).
\]
Thus at least one of players $2,4$ chooses $A$.

Both players $3,5$ must now choose $B$. Otherwise, a player
from $\{2,4\}$ choosing $A$ could move to $B$: the current
load at $A$ is at least $17$, the load at $B$ after the move
is at most $12$, and
\[
 6f_A(17)=\frac{78}{5}<\frac{55}{3}=5f_B(12).
\]
If exactly one of players $2,4$ chooses $A$, either player
from $\{3,5\}$ can move to $A$, because
\[
 2f_B(9)<18<\frac{91}{5}=7f_A(17).
\]
If both players $2,4$ choose $A$, either of them can move to
$B$, because
\[
 6f_A(16)=\frac{222}{5}<\frac{89}{2}<5f_B(9).
\]
Here $89/10<f_B(9)<9$. Thus every case admits a strictly
profitable unilateral deviation, contradicting equilibrium.
\end{proof}

\subsection{Proof of Proposition \ref{prop:utility-no-fip}}
\label{app: utility-no-fip}

\begin{proof}
Let $N=\{1,2,3,4,5\}$, $R=\{A,B\}$, and
$S_i=\{\{A\},\{B\}\}$ for every $i\in N$. Specify
$W=(w_{ir})$ by
\[
W=\bordermatrix{
   & A & B\cr
 1 &17 &13\cr
 2 & 7 & 7\cr
 3 &10 &13\cr
 4 &18 &19\cr
 5 &23 &22\cr
}
\]
and define, for $x>0$,
\[
\begin{aligned}
 f_A(x)&=\min\left\{10+\frac{40}{x},\,
             \max\left\{\frac{380}{x},8+\frac{44}{x}\right\},\,
             \frac{500}{x}\right\},\\
 f_B(x)&=\max\left\{\frac{372}{x},7+\frac{85}{x}\right\}.
\end{aligned}
\]
A function $h(x)=c+d/x$, where $c\geq0$ and $d>0$, is
strictly positive, continuous, and strictly decreasing. Moreover,
for every $z\geq0$,
\[
 wh(z+w)=cw+\frac{dw}{z+w}
\]
is nondecreasing in $w>0$. These properties are preserved
under finite pointwise minima and maxima. For own-weight
monotonicity, this follows from
\[
 w\min_k h_k(z+w)=\min_k\{wh_k(z+w)\},
\]
and the analogous identity for the maximum. Consequently,
$\Gamma^U\in\mathcal{G}_s^U$ and own-weight monotonicity holds.

For brevity, write $A$ and $B$ for the singleton strategies
$\{A\}$ and $\{B\}$, respectively. Write each strategy profile
as $\boldsymbol{s}=(s_1,\ldots,s_5)$, with coordinates in player order.
Consider the following cycle of strategy profiles, where the label
above each arrow is the index of the player changing her strategy:
\[
\begin{aligned}
 \boldsymbol{s}^{0}
 &=(A,A,A,B,A)\xrightarrow{1}(B,A,A,B,A)
   \xrightarrow{2}(B,B,A,B,A)\\
 &\quad\xrightarrow{3}(B,B,B,B,A)
   \xrightarrow{4}(B,B,B,A,A)
   \xrightarrow{1}(A,B,B,A,A)\\
 &\quad\xrightarrow{5}(A,B,B,A,B)
   \xrightarrow{2}(A,A,B,A,B)
   \xrightarrow{4}(A,A,B,B,B)\\
 &\quad\xrightarrow{3}(A,A,A,B,B)
   \xrightarrow{5}(A,A,A,B,A)=\boldsymbol{s}^{0}.
\end{aligned}
\]
Each player moves once in each direction. Direct substitution
gives the following utility gains:
\[
\renewcommand{\arraystretch}{2.6}
\setlength{\arraycolsep}{12pt}
\begin{array}{c|cc}
 i & \text{Gain at }A\to B & \text{Gain at }B\to A \\ \hline
 1 & \dfrac{913}{456} & \dfrac{2}{319}     \\[4pt]
 2 & \dfrac{7}{26}    & \dfrac{1}{6}       \\[4pt]
 3 & \dfrac{17}{132}  & \dfrac{277}{918}   \\[4pt]
 4 & \dfrac{19}{378}  & \dfrac{5909}{2132} \\[4pt]
 5 & \dfrac{151}{609} & \dfrac{5012}{2337}
\end{array}
\]
Every gain is strictly positive. Repeating the cycle therefore
gives an infinite improvement path, so the game does not have the finite improvement property (FIP). Since each player has exactly two strategies, the game does not have the finite best-reply property (FBRP) either.
\end{proof}

\subsection{Proof of Proposition \ref{prop:cost-no-fip}}
\label{app: cost-no-fip}
\begin{proof}
Let $N=\{1,2,3,4,5\}$, $R=\{A,B\}$, and
$S_i=\{\{A\},\{B\}\}$ for every $i\in N$. Specify
$W=(w_{ir})$ by
\[
W=\bordermatrix{
   & A & B\cr
 1 & 3 &16\cr
 2 & 7 &11\cr
 3 &16 & 1\cr
 4 &19 &15\cr
 5 & 9 &30\cr
}
\]
and define, for $x>0$,
\[
 c_A(x)=1+\frac{53}{1+3^{59-2x}},
 \qquad
 c_B(x)=10+\frac{7}{1+3^{88-2x}}.
\]
Both cost functions are strictly positive, infinitely differentiable,
and strictly increasing, so $\Gamma^C\in\mathcal{G}_s^C$.

We write $A$ and $B$ for the singleton strategies
$\{A\}$ and $\{B\}$, respectively. Write each strategy profile
as $\boldsymbol{s}=(s_1,\ldots,s_5)$, with coordinates in player order.
Consider the following cycle of strategy profiles, where the label
above each arrow is the index of the player changing her strategy:
\[
\begin{aligned}
 \boldsymbol{s}^{0}
 &=(A,A,A,B,A)\xrightarrow{1}(B,A,A,B,A)
   \xrightarrow{2}(B,B,A,B,A)\\
 &\quad\xrightarrow{3}(B,B,B,B,A)
   \xrightarrow{4}(B,B,B,A,A)
   \xrightarrow{1}(A,B,B,A,A)\\
 &\quad\xrightarrow{5}(A,B,B,A,B)
   \xrightarrow{2}(A,A,B,A,B)
   \xrightarrow{4}(A,A,B,B,B)\\
 &\quad\xrightarrow{3}(A,A,A,B,B)
   \xrightarrow{5}(A,A,A,B,A)=\boldsymbol{s}^{0}.
\end{aligned}
\]
Direct substitution gives the following strict lower bounds on the
moving player's cost decrease, in the order of the arrows
(read down the left column, then down the right column):
\[
\begin{alignedat}{2}
 3c_A(35)-16c_B(31)&>1,
 &\qquad 9c_A(31)-30c_B(42)&>166,\\
 7c_A(32)-11c_B(42)&>265,
 &\qquad 11c_B(42)-7c_A(29)&>11,\\
 16c_A(25)-c_B(43)&>5,
 &\qquad 19c_A(29)-15c_B(46)&>17,\\
 15c_B(43)-19c_A(28)&>105,
 &\qquad c_B(46)-16c_A(26)&>\tfrac12,\\
 16c_B(28)-3c_A(31)&>3,
 &\qquad 30c_B(45)-9c_A(35)&>3.
\end{alignedat}
\]
Every move strictly decreases the moving player's cost.
Repeating the cycle gives an infinite improvement path,
so the game does not have the finite improvement property (FIP). Since each player has exactly two strategies, the game does not have the finite best-reply property (FBRP) either.
\end{proof}

\subsection{Proof of Proposition \ref{prop:four-resources-no-pne}}
\label{app: utility 4}
\begin{proof}
Let $N=\{1,2,3,4,5,6\}$, $R=\{A,B,C,D\}$, and
$S_i=\{\{A\},\{B\},\{C\},\{D\}\}$ for every $i\in N$.
Set
\[
 (\mu_A,\mu_B,\mu_C,\mu_D)=(20,17,24,15),
 \qquad
 W=\bordermatrix{
       & A & B & C & D\cr
     1 &12 &10 & 1 & 1\cr
     2 & 1 & 1 &37 &38\cr
     3 & 1 & 2 & 8 & 1\cr
     4 & 1 & 3 & 1 & 5\cr
     5 & 6 & 1 & 1 & 2\cr
     6 & 1 & 1 &22 & 1\cr
 }.
\]
Define $f_r(x)=\mu_r/x$ for $x>0$. These functions are strictly positive,
continuous, and strictly decreasing, so $\Gamma^U\in\mathcal{G}_s^U$.
They also satisfy own-weight monotonicity, since
$wf_r(q+w)=\mu_rw/(q+w)$ is nondecreasing in $w>0$ for every $q\geq0$.

Suppose that $\boldsymbol{s}^{*}$ is a PNE. Throughout the proof,
we write
\[
N_r=\{i\in N:r\in s_i^{*}\},\qquad
\ell_r=\ell_r(\boldsymbol{s}^{*})
      =\sum_{i\in N_r}w_{ir},
\qquad
U_i=U_i(\boldsymbol{s}^{*}).
\]
We show that (i) every resource is occupied and exactly two resources
contain two players each (Steps 1--5, which also establish auxiliary facts
used later), (ii) player~$1$ chooses $A$ (Step~6), (iii) player~$4$ is
alone at $B$ (Step~7), and (iv) no choice of player~$3$ is consistent with
equilibrium (Step~8).

\emph{Step 1: every resource is occupied.} Otherwise, each player could
obtain at least $15$ by choosing an empty resource, so the sum of
equilibrium utilities would be at least $6\cdot15=90$, whereas the total
available amount is only $\mu_A+\mu_B+\mu_C+\mu_D=76$.

\emph{Step 2: lower bounds on equilibrium utilities.} Fix a player $i$.
If some resource contains none of the other players, choosing it gives
$i$ a utility of at least $15$. Otherwise, each resource contains at
least one of the other five players, so no resource contains more than
two of them. Hence, by choosing a resource $r_i$, player $i$ obtains at
least $\mu_{r_i}w_{ir_i}/(w_{ir_i}+m_i)$, where $m_i$ is the sum of the
two largest weights of the other players at $r_i$. With the following
choices of $r_i$, this gives the bounds $b_i$:
\[
\begin{array}{c|cccccc}
 i & 1 & 2 & 3 & 4 & 5 & 6\\ \hline
 r_i & A & C & C & B & A & C\\
 m_i & 6+1 & 22+8 & 37+22 & 10+2 & 12+1 & 37+8\\[2pt]
 b_i & \dfrac{240}{19} & \dfrac{888}{67} & \dfrac{192}{67}
     & \dfrac{17}{5} & \dfrac{120}{19} & \dfrac{528}{67}
\end{array}
\]
Since every $b_i$ is less than $15$, we have $U_i\geq b_i$ for every
player $i$ in both cases. This bound holds regardless of which resource
player $i$ uses in equilibrium, since she can always deviate to $r_i$.

\emph{Step 3: possible pairs.} If players $i$ and $j$ share resource
$r$, then $U_i\leq \mu_rw_{ir}/(w_{ir}+w_{jr})$, and this holds whether
or not other players also use $r$. Applying this inequality to both
players and using $U_i\geq b_i$ and $U_j\geq b_j$ leaves only the
following pairs:
\[
\begin{array}{c|l}
 \text{Resource}&\text{Possible pairs}\\ \hline
 A&\{1,5\},\ \{3,4\},\ \{3,6\},\ \{4,6\}\\
 B&\{1,4\},\ \{3,4\},\ \{5,6\}\\
 C&\{2,3\},\ \{2,6\},\ \{3,6\},\ \{4,5\}\\
 D&\{3,5\}
\end{array}
\]
For example, players $3$ and $5$ cannot share $A$, because player $3$
would receive at most $20/7<192/67=b_3$. In particular, any two players
who use the same resource must form one of the pairs in this table.

\emph{Step 4: $N_C\subseteq\{2,3,6\}$.} Suppose that $C$ contains
player $1$, $4$, or $5$. By the pair table, player $1$ cannot share $C$
with anyone, and players $4$ and $5$ can share it only with each other.
Hence $N_C$ is $\{1\}$, $\{4\}$, $\{5\}$, or $\{4,5\}$, so that
$\ell_C\leq2$ and $2\notin N_C$. Player $2$ then receives at most
$\max_{r\neq C}\mu_r=20$, whereas moving to $C$ would give her at least
$24\cdot37/39=888/39>20$.

\emph{Step 5: no resource contains three or more players.} Since all
four resources are occupied by six players, no resource contains more
than three. By Step 3, every two players in a triple must form a
possible pair. At $B$ and $D$, no three players are pairwise compatible,
as a glance at the pair table shows. This leaves only $\{3,4,6\}$ at $A$
and $\{2,3,6\}$ at $C$. The former violates $U_6\geq b_6$, since $20/3<528/67$. For the
latter, players $1$, $4$, and $5$ occupy $A$, $B$, and $D$, one at each
resource. Player $3$ receives $192/67$ at $C$; moving to $B$, she would
receive $34/5>192/67$ if $N_B=\{4\}$, and even more if $N_B=\{5\}$. Hence
$N_B=\{1\}$. If $N_A=\{4\}$ and $N_D=\{5\}$, player $5$ could move from
$D$ to $A$ and obtain $120/7>15$. Hence $N_A=\{5\}$ and $N_D=\{4\}$. But
then player $2$ can move from $C$ to $D$, since
\[
 \frac{570}{43}-\frac{888}{67}=\frac{6}{2881}>0.
\]
Consequently, every resource contains one or two players. With six
players and four resources, exactly two resources contain two players
each, and the other two contain one player each.

\emph{Step 6: player $1$ chooses $A$.} By Step 4, player $1$ does not
choose $C$. Suppose first that she chooses $B$. If she shares $B$, her
partner is player $4$ by the pair table, and $U_1=170/13$. Then $A$
contains neither player $1$ nor player $4$, so by the pair table it
contains either a single player, of weight at most $6$, or the pair
$\{3,6\}$; in both cases $\ell_A\leq6$. Moving to $A$ would give player
$1$ at least $240/18>170/13$. If she is alone at $B$, then $U_1=17$, and
moving to $A$ gives her $240/(12+\ell_A)$, which exceeds $17$ unless
$\ell_A\geq36/17>2$. The possible pairs at $A$ without player $1$ have
total weight $2$, and among single players only player $5$ has weight
above $2$ at $A$. Hence $N_A=\{5\}$. Since $A$ and $B$ then contain one
player each, by Step 5 both $C$ and $D$ contain pairs. But the only
possible pair at $D$ is $\{3,5\}$, and player $5$ is at $A$, a
contradiction.

Suppose next that player $1$ chooses $D$. By the pair table, she is
alone there, so $U_1=15$, and moving to $A$ gives her $240/(12+\ell_A)$,
which exceeds $15$ unless $\ell_A\geq4$. As before, this forces
$N_A=\{5\}$. The remaining players $2$, $3$, $4$, and $6$ then form pairs
at $B$ and $C$. By Step 4, player $4$ is at $B$, and the only possible
pair at $B$ among these players is $\{3,4\}$. Hence $N_B=\{3,4\}$ and
$N_C=\{2,6\}$. But player $3$ can move from $B$ to $D$, since
$15/2>34/5$. Hence $1\in N_A$.

\emph{Step 7: player $4$ is alone at $B$.} Player $4$ cannot share $A$
with player $1$ by the pair table, and she does not choose $C$ by
Step 4. Suppose that she chooses $D$; by the pair table, she is alone
there. If $5\in N_A$, then $N_A=\{1,5\}$ and $U_1=40/3$. In this case,
the players at $B$ belong to $\{2,3,6\}$, and none of these can share
$B$ with each other, so $B$ contains a single player of weight at most
$2$. Then player $1$ can move to $B$ and obtain at least $170/12>40/3$.
Thus $5\notin N_A$, and since player $1$ can share $A$ only with player
$5$, $N_A=\{1\}$. With $N_A=\{1\}$ and $N_D=\{4\}$, the remaining players
$2$, $3$, $5$, and $6$ form pairs at $B$ and $C$. By Step 4, player $5$ is
at $B$, and the only possible pair at $B$ containing player $5$ is
$\{5,6\}$. Hence $N_B=\{5,6\}$ and $N_C=\{2,3\}$. But player $3$ can
move from $C$ to $B$, since $34/4>192/45$. Therefore $4\in N_B$.

Moreover, player $4$ is alone at $B$. Her only possible partners at $B$
are players $1$ and $3$, and player $1$ is at $A$. Suppose that
$N_B=\{3,4\}$. Then $U_4=51/5$, and moving to $D$ gives player $4$ the
utility $75/(5+\ell_D)$. Player $3$ is at $B$, so by the pair table $D$
contains a single player. If this player is not player $2$, then
$\ell_D\leq2$, and player $4$ can move to $D$, since $75/7>51/5$. Hence
$N_D=\{2\}$. Since $B$ contains a pair and $D$ a single player, exactly
one of $A$ and $C$ contains a pair. The remaining players are $5$ and $6$.
By Step 4, player $5$ is not at $C$, so she is at $A$. This gives
$N_A=\{1,5\}$ and $N_C=\{6\}$. But then player $2$ can move from $D$ to
$C$, since $888/59>15$. Hence $N_B=\{4\}$.

\emph{Step 8: no choice of player $3$ is consistent with equilibrium.}
By Steps 6 and 7, $A$ contains player $1$ and $N_B=\{4\}$, so by Step 5
exactly two of the resources $A$, $C$, $D$ contain pairs. The only
possible pair at $A$ containing player $1$ is $\{1,5\}$, and the only
possible pair at $D$ is $\{3,5\}$. Both contain player $5$, so $A$ and
$D$ cannot both contain pairs, and $C$ must contain a pair. Player $3$
cannot share $A$ with player $1$, and $N_B=\{4\}$. If $3\in N_C$, she
shares $C$ with player $2$ or $6$ and receives at most $192/30$, whereas
moving to $B$ gives her $34/5>192/30$. Thus $3\in N_D$ and, by Step 4,
$N_C=\{2,6\}$. Player $5$ is then at $A$ or at $D$. If $N_A=\{1,5\}$ and
$N_D=\{3\}$, player $5$ can move from $A$ to $D$, since $10>20/3$. If
$N_A=\{1\}$ and $N_D=\{3,5\}$, player $3$ can move from $D$ to $B$, since
$34/5>5$. Every possibility contradicts equilibrium.
\end{proof}

\subsection{Proof of Proposition \ref{prop: no NE costs 4}}
\label{app: costs 4}
\begin{proof}
Let $N=\{1,2,3,4\}$, $R=\{A,B,C,D\}$, and
$S_i=\{\{A\},\{B\},\{C\},\{D\}\}$ for every $i\in N$. Set
\[
 W=\bordermatrix{
       & A   & B   & C   & D\cr
     1 & 1   & 3   & 200 & 200\cr
     2 & 200 & 200 & 1   & 1\cr
     3 & 200 & 2   & 10  & 200\cr
     4 & 200 & 1   & 200 & 2\cr
 }.
\]
Let $\tau(x)=\min\{1,\max\{0,x\}\}$ be the projection of $x$ on $[0,1]$,
and set
\begin{align*}
 c_A(x)&=420+\frac{x}{1000},\\
 c_B(x)&=60+60\tau(x-3)+60\tau(x-4)+\frac{x}{1000},\\
 c_C(x)&=10+40\tau(x-10)+\frac{x}{1000},\\
 c_D(x)&=6+30\tau(x-1)+18\tau(x-2)+\frac{x}{1000}.
\end{align*}
These functions are strictly positive, continuous, and strictly
increasing, so $\Gamma^C\in\mathcal{G}_s^C$.

First, a choice with weight $200$ cannot occur in equilibrium. Indeed,
all loads in this game are at most $800$, so $6\leq c_r(x)<421$ for every
resource $r$ at every possible load. A choice with weight $200$ therefore
costs at least $1200$, whereas every player has an alternative of weight
at most $2$, which costs less than $842$ regardless of the other players'
choices. Consequently, every equilibrium must satisfy
\[
 s_1\in\{A,B\},\quad s_2\in\{C,D\},\quad s_3\in\{B,C\},\quad
 s_4\in\{B,D\}.
\]

For readability, we omit the term $x/1000$ in the calculations below. In
these calculations, all loads are at most $15$ and all weights at most
$10$, so this term changes any cost by less than $0.15$, whereas every
comparison below has a margin of at least $4$. We need the term only for
the strict monotonicity of $c_r$ and for $\lim_{x\to\infty}c_r(x)=\infty$
in Section~5.3.

We distinguish two cases, according to the choice of player~$3$.

Suppose that player $3$ chooses $B$. Player $1$ must choose $A$: choosing
$B$ would cost at least $540$, instead of $420$ at $A$. Player $4$ must
then choose $B$, where the cost is $60$, rather than at least $72$ at $D$.
With player $4$ at $B$, player $2$ chooses $D$, paying $6$ instead of $10$
at $C$. Thus, the only possible equilibrium in this case is
$(A,D,B,B)$. But player $3$ can move from $B$ to $C$ and reduce her cost
from $120$ to $100$.

Suppose that player $3$ chooses $C$. Player $1$ must choose $B$: her cost
there is at most $360$, instead of $420$ at $A$. Player $4$ must then
choose $D$, paying at most $108$, rather than $120$ at $B$. Player $2$
consequently chooses $C$, paying $50$ instead of $54$ at $D$. Thus, the
only possible equilibrium in this case is $(B,C,C,D)$. But player $3$ can
move from $C$ to $B$ and reduce her cost from $500$ to $360$.

Both possible choices of player $3$ lead to a contradiction.
\end{proof}

\bibliographystyle{te}
\bibliography{bibliography}

\end{document}